\documentclass[%
 reprint,
 amsmath,amssymb,
 aps,
 superscriptaddress
]{revtex4-2}

\usepackage{graphicx}% Include figure files
\usepackage{dcolumn}% Align table columns on decimal point
\usepackage{bm}% bold math
\usepackage[utf8]{inputenc}
\usepackage{physics}
\usepackage{bbm}
\usepackage[dvipsnames]{xcolor}
\UseRawInputEncoding %fixes an error related to bib file
\usepackage[french,english]{babel}
\usepackage{soul}
\usepackage{tabularray}

\usepackage[hidelinks]{hyperref}
\usepackage{cleveref}
\usepackage[T1]{fontenc}
\hypersetup{colorlinks=true,linkcolor=blue}
\usepackage{graphicx,amsmath,tikz}
\usetikzlibrary{arrows.meta,decorations.pathmorphing}

\colorlet{RED}{red}

\newcommand{\rv}{\boldsymbol r}
\newcommand{\kv}{\boldsymbol k}
\newcommand{\Rv}{\boldsymbol R}

\newcommand{\xhat}{\hat{\boldsymbol x}}
\newcommand{\yhat}{\hat{\boldsymbol y}}
\newcommand{\ahat}{\hat{\boldsymbol\alpha}}

\newcommand{\ellxi}{\ell_{xi}}
\newcommand{\ellyi}{\ell_{yi}}

\begin{document}

\preprint{APS/123-QED}

\title{Intrinsic Error Suppression of Two-Qubit Gates between Mobile Spins}

\author{Daniel Q. L. Nguyen}
\email{q.l.d.nguyen@tudelft.nl}
\affiliation{QuTech and Kavli Institute of Nanoscience, Delft University of Technology, Delft, Netherlands}
\author{{\L}ukasz Cywi{\'n}ski}
\affiliation{Institute of Physics, Polish Academy of Sciences, Warsaw, Poland}
\author{Stefano Bosco}
\affiliation{QuTech and Kavli Institute of Nanoscience, Delft University of Technology, Delft, Netherlands}
\author{Maximilian Rimbach-Russ}
\affiliation{QuTech and Kavli Institute of Nanoscience, Delft University of Technology, Delft, Netherlands}

\date{\today}

\begin{abstract}
Exchange-based two-qubit gates in semiconductor spin-qubit processors are particularly susceptible to local charge noise. Here, we show that shuttling an exchange-coupled double quantum dot during the gate can intrinsically suppress the resulting phase errors. We develop a linear-response theory of the exchange interaction to spatially and temporally fluctuating electrostatic potentials and identify two complementary mechanisms of error suppression. First, motion averages exchange fluctuations from spatially separated noise sources through motional narrowing. Second, the exchange response to a local perturbation changes sign as the perturbation passes from a dot to the interdot barrier. Shuttling along the interdot axis therefore intrinsically refocuses slowly varying perturbations, allowing the resulting over- and under-rotations to cancel within a single passage. For realistic $1/f$ charge noise, we predict a tenfold reduction in the exchange phase variance relative to a stationary gate after a shuttled distance of less than $1~\mu$m in parallel lanes. Shuttling along the interdot axis yields an additional order of magnitude over the same distance and up to three orders of magnitude at longer but realistic shuttling distances. Significant suppression persists in the presence of substantial static charge disorder. We further propose a discrete implementation compatible with sparse qubit arrays. Our results establish qubit motion as a resource for suppressing exchange noise during entangling operations.

\end{abstract}

\maketitle

\section{Introduction}
\begin{figure}[t]
  \centering
  \resizebox{\linewidth}{!}{\input{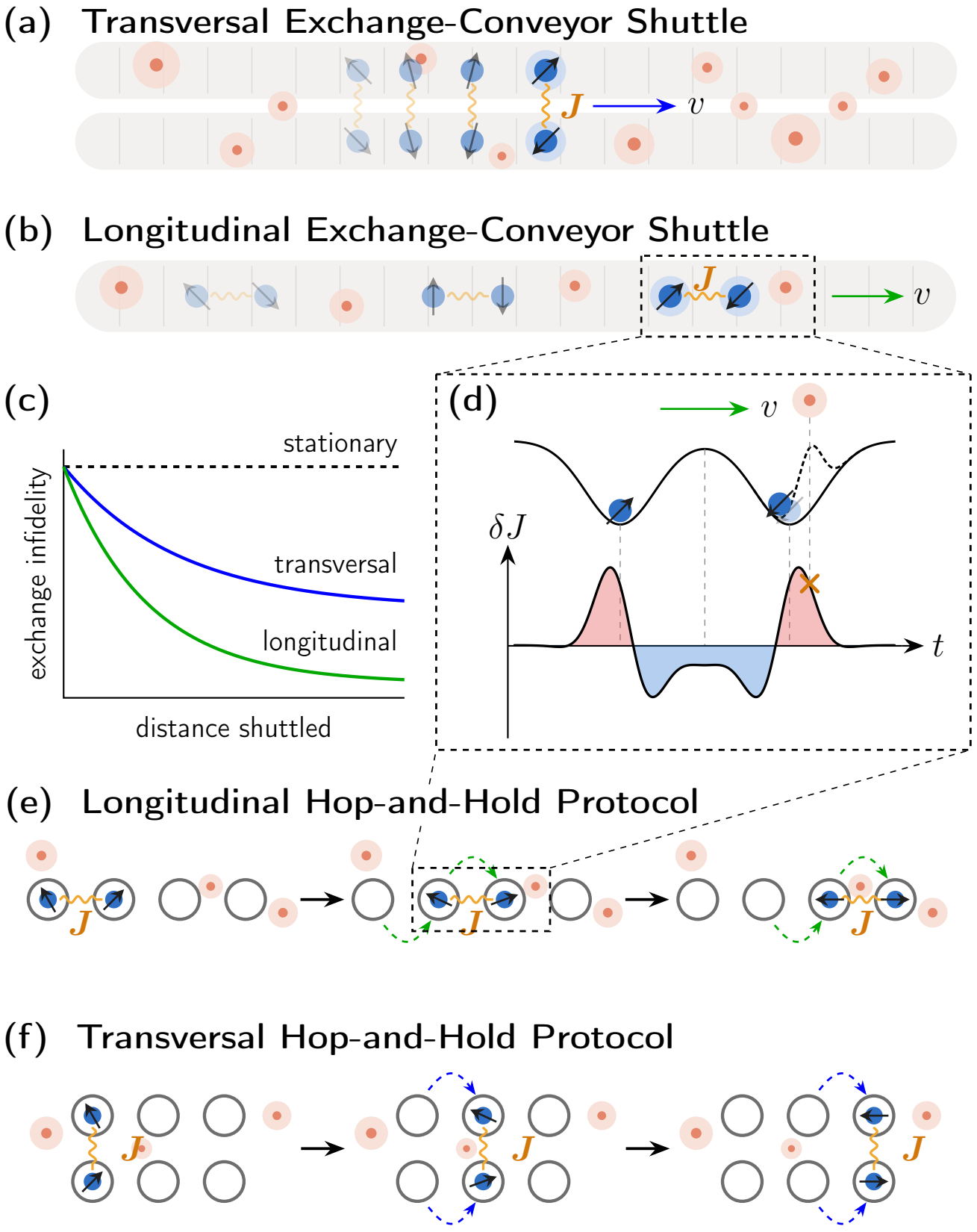}}
  \caption{(a) Transversal and (b) longitudinal exchange-conveyor shuttle. An exchange-coupled double quantum dot (blue) is shuttled at velocity $v$ while the exchange $J$ remains on, either with one dot in each of two parallel lanes, perpendicular to the interdot axis, or with both dots in one lane, along the interdot axis. Red circles indicate local charge-noise sources. (c) Schematic of the exchange infidelity versus the shuttled distance. Shuttling the exchange-coupled spins over a certain distance suppresses the exchange infidelity compared with pulsing the two-qubit gate with stationary spins (dashed), more strongly for longitudinal than for transversal shuttling. (d) Longitudinal shuttling past a local perturbation (red). The exchange response $\delta J$ depends on where the perturbation sits relative to the double-dot center. Through the motion of the double dot, the noise is self-refocusing. (e) Longitudinal and (f) transversal hop-and-hold protocol, a possible implementation in a sparse qubit array. The two spins accumulate exchange while holding at a sequence of sites and hop to neighboring empty dots (open circles) with the exchange switched off (dashed arrows), so that the noise is sampled only at the hold positions.}
  \label{fig:schematic}
\end{figure}
Recent advances have shown that semiconductor spin qubits are a promising platform for quantum computing~\cite{lossQuantumComputationQuantum1998,Burkard2023-ex,xueQuantumLogicSpin2022a,madzikPrecisionTomographyThreequbit2022,millsTwoqubitSiliconQuantum2022,abrahamDigitallyControlledSilicon2026,undsethWeightfourParityChecks2026,dijkemaSimultaneousOperation18qubit2026,ivlevSparseQubitOperation2026a}. Fault-tolerant operation, however, requires all operation errors to stay well below the threshold of the error-correcting code~\cite{nielsen2000quantum}. While single-qubit gate fidelities can approach $99.999\%$~\cite{wuSimultaneousHighfidelitySinglequbit2026,takedaAssessingFidelitylimitingFactors2026}, two-qubit gates lag behind: fidelities above $99\%$ have been demonstrated~\cite{noiriFastUniversalQuantum2022,xueQuantumLogicSpin2022a,madzikPrecisionTomographyThreequbit2022,millsTwoqubitSiliconQuantum2022}, but routinely achieving them in larger devices remains challenging, and two-qubit gates continue to make up much of the error budget in recent experiments~\cite{undsethWeightfourParityChecks2026,ivlevSparseQubitOperation2026a}. These errors originate mainly from charge noise, which is predominantly local~\cite{yonedaNoisecorrelationSpectrumPair2023,rojas-ariasInferringChargeNoiseSource2026} and low frequency~\cite{yonedaQuantumdotSpinQubit2018,connorsChargenoiseSpectroscopySi2022}. The exchange interaction that enables two-qubit gates depends approximately exponentially on applied voltages and is therefore particularly sensitive to this noise~\cite{burkardCoupledQuantumDots1999,martinsNoiseSuppressionUsing2016,reedReducedSensitivityCharge2016,zajacResonantlyDrivenCNOT2018,willmesExchangeInteractionGatedefined2025}. Furthermore, many protocols allow for the suppression of low-frequency single-qubit noise via dynamical decoupling~\cite{violaDynamicalSuppressionDecoherence1998,Cywinski2008-aj,ezzellDynamicalDecouplingSuperconducting2023,nguyenColorItCode2026}, where the noise effect is refocused using periodic pulses such that it cancels out. However, refocusing noise in the exchange interaction is challenging: since the exchange cannot easily be reversed in sign and exchange fluctuations scale with the amplitude, the required pulse sequences are complicated and lengthy~\cite{wangCompositePulsesRobust2012,ichikawaMinimalRobustComposite2013,kestnerNoiseResistantControlSpin2013,wangRobustQuantumGates2014,wangNoisecompensatingPulsesElectrostatically2014,gungorduPulseSequenceDesigned2018,sunFullPermutationDynamicalDecoupling2024}. In parallel, coherent spin shuttling has matured into a tool for interfacing spin qubits over micrometer distances~\cite{Struck2024,vanriggelen-doelmanCoherentSpinQubit2024,DeSmet2025,beerConveyormodeElectronShuttling2026,ademiDistributingEntanglementSemiconductor2026} and for implementing gates on mobile qubits~\cite{wangOperatingSemiconductorQuantum2024,unseldBasebandControlSingleelectron2025,matsumotoTwoqubitLogicTeleportation2026,smetSpinQubitOperations2026}, and it underlies recent experiments and architecture proposals~\cite{ivlevSparseQubitOperation2026a,undsethWeightfourParityChecks2026,caiLoopedPipelinesEnabling2023,siegelEarlyFaultTolerance2024,Knne2024,siegelQuantumSnakesPlane2026,siegelNeSTUltrahighrateQLDPC2026,chadwickCAbLECAREfficientlyScheduling2026,tangHighrateQuantumLDPC2026}.

Shuttling is mostly regarded as a means to increase connectivity and reduce hardware constraints~\cite{Taylor2005,langrockBlueprintScalableSpin2023,vandersypenInterfacingSpinQubits2017}. Here we instead propose to use it to improve the two-qubit gate itself, by spatially averaging the local perturbations that make the exchange interaction fluctuate. The underlying mechanism is motional narrowing. For single shuttled spins, a moving spin samples many uncorrelated noise sources along its path and therefore remains coherent longer than a stationary one~\cite{mortemousqueEnhancedSpinCoherence2021,Struck2024,langrockBlueprintScalableSpin2023,Bosco2024,krzywda2026coherenceprotectionmobilespin,nguyenSuppressingSpinQubit2026}. For an exchange-coupled double quantum dot, we demonstrate that the same mechanism reduces the variance of the accumulated exchange phase, which sets the infidelity of all exchange gates. However, we uncover a more subtle mechanism that follows from the dependence of the exchange coupling on the spatial profile of the electrostatic potential perturbing the double quantum dot. In a frame co-moving with the dots, the influence of spatio-temporal fluctuations of the potential on the exchange undergoes nontrivial filtering in the frequency and wavevector domains. Depending on the relation between the symmetry axis of the double quantum dot (the axis connecting the dots) and the shuttling direction, this filtering can significantly enhance the error suppression compared to naive motional narrowing, which results from sampling uncorrelated random values of the exchange at many locations.

In the exchange-conveyor shuttle (ECS), a double quantum dot is displaced smoothly while the exchange remains on. We consider the two protocols sketched in Fig.~\ref{fig:schematic}: transversal shuttling [Fig.~\ref{fig:schematic}(a)], perpendicular to the interdot axis, and longitudinal shuttling [Fig.~\ref{fig:schematic}(b)], parallel to it. In both cases, the double dot samples many noise sources along its path, so that the exchange fluctuations average out. For longitudinal shuttling, the exchange response additionally changes sign as a local perturbation passes the dots and the barrier, making the exchange fluctuations anticorrelated [Fig.~\ref{fig:schematic}(d)]. The resulting over- and under-rotations largely cancel, suppressing each slowly varying perturbation individually, beyond the spatial averaging over many perturbations [Fig.~\ref{fig:schematic}(c)].

We further propose a protocol for sparse qubit arrays~\cite{ivlevOperatingSemiconductorQubits2025,ivlevSparseQubitOperation2026a}, where not all dots are occupied. The idea can be implemented in discrete form with the hop-and-hold protocol [Figs.~\ref{fig:schematic}(e) and~\ref{fig:schematic}(f)]. Here, the double dot accumulates the exchange phase while holding at a sequence of sites and hops between them with the exchange switched off, sampling the noise sources only at discrete points.

The paper is structured as follows. Section~\ref{sec:summary} summarizes the main results. In Sec.~\ref{sec:Linear_response_theory} we develop a linear-response theory of the Heitler-London exchange interaction. Unlike a linear response to a single control parameter, such as a barrier voltage, the interdot distance or the detuning, we derive the response of the symmetric double dot to a weak, position-dependent disorder field, which is captured by a small set of spatial kernels. Section~\ref{sec:ECS} applies this theory to the ECS, from single perturbations to extended disorder fields with temporal correlations, and Sec.~\ref{sec:static_disorder} adds static charge disorder. Section~\ref{sec:sparse_array} discusses the hop-and-hold protocol. Section~\ref{sec:conclusion} concludes.

\section{Summary of the Results}\label{sec:summary}
\begin{table*}[t]
\caption{Summary of the exchange-conveyor shuttle (ECS, Sec.~\ref{sec:ECS}) and the hop-and-hold protocol (HAH, Sec.~\ref{sec:sparse_array}) for transversal (T) and longitudinal (L) shuttling, for the double-dot geometry considered in this work (Fig.~\ref{fig:2Kernels}) and time-dependent disorder with exponentially decaying autocorrelation function in space with correlation length $\lambda_c=30$~nm. Top: kernels through which a local perturbation changes the exchange (Sec.~\ref{sec:kernels}), their relative strength, and whether their contribution to the phase variance cancels in the long-distance limit (\checkmark) or remains (--) (Secs.~\ref{sec:smooth_protection} and \ref{sec:hop_protection}). Bottom: narrowing lengths for quasistatic noise (Secs.~\ref{sec:ECS_narrowing} and \ref{sec:hop_gates}), and distances needed to reach $\mathcal R=10^{-1}$ ($10^{-2}$) with $1/f$ noise [Figs.~\ref{fig:4Motional_Narrowing_In_Exchange}(b) and~\ref{fig:6Hop_and_Hold} with $\tau_{ir}=1\,\rm s$]. For HAH, lengths are given in units of the interdot distance $d\approx70$~nm. Details on the chosen parameters are given in Figs.~\ref{fig:2Kernels},~\ref{fig:4Motional_Narrowing_In_Exchange}, and~\ref{fig:6Hop_and_Hold}.}
\label{tab:summary}
\begin{ruledtabular}
\begin{tabular}{lllcccc}
 & & & \multicolumn{2}{c}{ECS} & \multicolumn{2}{c}{HAH}\\
Kernel & Exchange response to changes in\ldots & Impact & T & L & T & L\\
\hline
$W_B$ & the tunnel barrier height & Strong & -- & \checkmark & -- & --\\
$W_d$ & the interdot distance & Strong & -- & \checkmark & -- & \checkmark\\
$W_{\ell y}$ & the dot width along the interdot axis & Strong & -- & \checkmark & -- & --\\
$W_{\ell x}$ & the dot width perpendicular to the interdot axis & Weak & \checkmark & -- & -- & --\\
\hline
\multicolumn{3}{l}{Narrowing length $\lambda_{\rm nar}$ under quasistatic noise} & $62.7$~nm & $0.20$~nm & $1.12d$ & $0.45d$\\
\hline
\multicolumn{3}{l}{Shuttling distance required for $\mathcal R=10^{-1}$ ($10^{-2}$) under $1/f$ noise} & $0.7$ ($8.5$)~$\mu$m & $0.12$ ($0.59$)~$\mu$m & $13d$ ($150d$) & $7d$ ($66d$)\\
\end{tabular}
\end{ruledtabular}
\end{table*}
Charge noise and disorder give rise to electrostatic potentials that can fluctuate in space and time, which we describe by a disorder potential $\delta V(\rv,t)$. These fluctuations weakly perturb the exchange interaction, $J=J_0+\delta J$, where $J_0$ is the disorder-free exchange interaction and $\delta J$ the deviation caused by $\delta V$. These exchange fluctuations give rise to two-qubit gate errors
\begin{align}
    1-\bar F\propto\langle\delta\Phi^2\rangle,
    \label{eq:infidelity}
\end{align}
for $\langle\delta\Phi^2\rangle\ll1$. Here, $1-\bar F$ is the average gate infidelity~\cite{pedersenFidelityQuantumOperations2007}, $\delta\Phi=\int dt\,\delta J(t)/\hbar$ is the random contribution to the exchange phase within a single shot and $\langle\cdot\rangle$ denotes the average over noise realizations, i.e., over repeated shots of the experiment. Eq.~\eqref{eq:infidelity} holds, for instance, for controlled-phase gates in the Ising limit of a large Zeeman energy difference between the two spins compared with $J$, where $\delta\Phi$ over- or under-rotates the conditional phase~\cite{meunierEfficientControlledphaseGate2011,russHighfidelityQuantumGates2018,RimbachRuss2023}, and for SWAP-like two-qubit gates where exchange is much larger than the Zeeman energy difference~\cite{lossQuantumComputationQuantum1998}. Later in Sec.~\ref{sec:Linear_response_theory} we compute $\delta J$ explicitly by deriving a linear-response theory of the exchange interaction to $\delta V(\rv,t)$.

In Secs.~\ref{sec:ECS_narrowing}~and~\ref{sec:hop_gates}, we quantify the improvement of the shuttled two-qubit gate by defining the ratio
\begin{align}
    \mathcal R=\frac{\langle\delta\Phi_{\rm sh}^2\rangle}{\langle\delta\Phi_{\rm st}^2\rangle}
    \label{eq:ratio_def}
\end{align}
between the phase variance of the shuttled gate and that of the same gate pulsed on a stationary double dot. A value $\mathcal R<1$ signifies an improvement through shuttling, and by Eq.~\eqref{eq:infidelity} it equals the ratio of the corresponding infidelities, which makes $\mathcal R$ our figure of merit.

For disorder with the same statistics throughout the device and a correlation length $\lambda_c$, we find that at long shuttled distances $L=vT$ with $v$ and $T$ denoting velocity and gate time, respectively, the phase variance decreases inversely with the distance,
\begin{align}\label{eq:longdistance_smooth_R}
    \mathcal R\approx\frac{\lambda_{\rm nar}}{L}.
\end{align}
An analogous result is known for single shuttled spins, where the single-qubit phase variance is suppressed~\cite{langrockBlueprintScalableSpin2023,Struck2024,mokeevModelingDecoherenceFidelity2024,zhangDecoherenceFidelityEnhancement2025b}. Unlike there, the narrowing length $\lambda_{\rm nar}$, which sets how effective motional narrowing is, is not simply set by the spatial correlation length $\lambda_c$. The double dot acts as a local probe of the disorder: how strongly, and with which sign, the exchange responds to a bump in the potential depends on where the bump sits relative to the dots. Near a dot a positive bump increases the exchange, while in the barrier region between the dots it decreases it [Fig.~\ref{fig:schematic}(d)]. As a result, $\lambda_{\rm nar}$ depends on the shuttling direction and the double-dot geometry. Importantly, it captures two effects: the spatial averaging of many perturbations and the intrinsic self-refocusing of each local noise source as it is passed, which significantly suppresses the net over- and under-rotation of individual perturbations (Sec.~\ref{sec:smooth_protection}). We find that $\lambda_{\rm nar}$ can be orders of magnitude shorter than $\lambda_c$ for longitudinal shuttling.

The linear-response theory of Sec.~\ref{sec:Linear_response_theory} shows that, for two identical dots placed symmetrically about their midpoint, the exchange responds to a local perturbation through four distinct mechanisms: changes of the barrier height between the dots, of the interdot distance, and of the lateral size of the dots along and perpendicular to the interdot axis. Each mechanism is described by a kernel (Sec.~\ref{sec:kernels}) and acts as a noise channel for the exchange. In the long-distance limit, some kernels cancel fully and do not contribute to the phase error of a given protocol. Table~\ref{tab:summary} lists these channels, which of them cancel for each protocol, the resulting narrowing lengths under quasistatic noise, and the distances needed to suppress the phase variance by one or two orders of magnitude under realistic $1/f$ noise.

These results assume that static charge disorder is weak or has been calibrated away. Additional strong static disorder makes the noiseless exchange vary beyond the linear response regime along the path, and the cancellation of over- and under-rotations in longitudinal shuttling [Fig.~\ref{fig:schematic}(d)] is sensitive to such variations. Surprisingly, we find that the protocol works even in the presence of these fluctuations in the disorder-free exchange. Instead of calibrating the entire exchange landscape we find in Sec.~\ref{sec:static_disorder} that calibration is required only at pronounced peaks in the exchange landscape to maintain significant improvement in two-qubit gate fidelities in our protocol.

The hop-and-hold protocol [Figs.~\ref{fig:schematic}(e) and~\ref{fig:schematic}(f)] is presented in Sec.~\ref{sec:sparse_array} and also summarized in Table~\ref{tab:summary}. Instead of moving continuously, the spins hop between the sites of the array with the exchange off and accumulate the exchange phase while holding at each site, so that the shuttled distance is replaced by the number of sites times the interdot distance $d$. We find that one or two orders of magnitude improvement can be achieved if the exchange interaction is averaged over $\sim 10$ or $100$ double dot sites, respectively, with the longitudinal analogue requiring fewer holds than the transversal protocol.
\section{Exchange Linear Response Theory}
\label{sec:Linear_response_theory}
\subsection{Kernel Method}
\label{sec:kernel_method}
To derive the response of exchange to voltage fluctuations we consider the two-particle Hamiltonian
\begin{equation}
    H(t) = H_0 + \delta V(\rv_1+\Rv,t) + \delta V(\rv_2+\Rv,t),
    \label{eq:H_maintext}
\end{equation}
where $H_0(\rv_1,\rv_2)=h(\rv_1)+h(\rv_2)+H_C(\rv_1,\rv_2)$ is the clean (disorder-free) two-particle Hamiltonian, including the single-particle Hamiltonian of the double-dot confinement $h(\rv)=-\frac{\hbar^2}{2m}\nabla^2+V_{\rm conf}(\rv)$, and the Coulomb repulsion $H_C(\rv_1,\rv_2)=e^2/(4\pi\epsilon_0\epsilon_r|\rv_1-\rv_2|)$. We derive the response of the resulting exchange interaction between the two particles to a weak disorder potential $\delta V(\rv,t)$, which can be time-dependent in the presence of spatio-temporal fluctuations. The vector $\boldsymbol R$ is the center-of-mass position of the two particles in the double dot. We work in the co-moving frame, in which the double dot sits fixed at the origin and the disorder is displaced relative to it. We further assume that the orbital level spacings are large enough that neither the time dependence of $\delta V$ nor the finite shuttling velocity excite orbital states, i.e., the orbitals follow $\delta V(\boldsymbol r+\boldsymbol R(t),t)$ adiabatically. We therefore neglect the dynamical correction $\propto\dot{\boldsymbol R}\cdot\boldsymbol p$, which only becomes relevant at velocities of $10^4$~m/s and larger~\cite{langrockBlueprintScalableSpin2023}.

If charge noise and disorder are sufficiently weak, the exchange responds linearly to $\delta V$. How strongly a local bump in the potential perturbs the exchange depends on where it sits relative to the double dot. For example, a positive bump in the barrier region between the dots raises the tunnel barrier and reduces the exchange, whereas a bump far away from the double dot has a negligible impact. We quantify this by introducing the kernel $W(\rv)$, which weights how strongly a change of the potential at position $\rv$ relative to the double-dot center changes the exchange. To linear order, all contributions add up,
\begin{subequations}
\begin{align}
    J(\Rv,t)=&J_0 + \delta J(\Rv,t),\label{eq:J_HeitlerLondon}\\
    \delta J(\Rv,t)=&\int d^2r\, W(\rv)\delta V(\rv+\Rv,t) + O(\delta V^2),\label{eq:delta_J_HeitlerLondon}
\end{align}
\end{subequations}
with $J_0$ being the disorder-free exchange energy. For a disorder potential $\delta V(\rv)$ that is time-independent within a shot, we write $J(\Rv)$ and $\delta J(\Rv)$.

\subsection{Kernels within the Heitler-London Approximation}
\label{sec:kernels}
\begin{figure}
    \centering
    \includegraphics[width=1\linewidth]{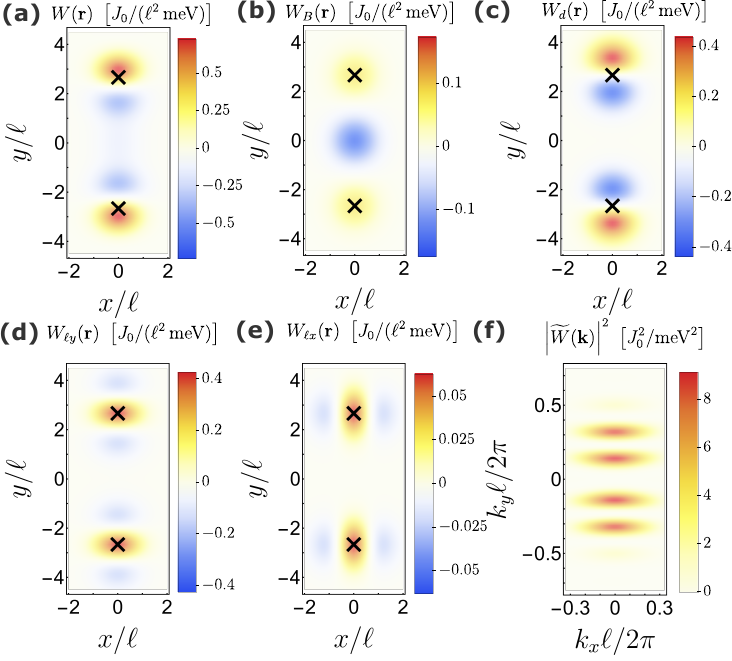}
    \caption{Linear-response kernels of the symmetric double dot with isotropic confinement, $\ell_{V,x}=\ell_{V,y}$. (a) Total kernel $W$ [Eq.~\eqref{eq:J_total_kernel_main}] and (b)--(e) its contributions $W_B$, $W_d$, $W_{\ell y}$ and $W_{\ell x}$ [Eqs.~\eqref{eq:WB_main}--\eqref{eq:Wlx_main}], with lengths in units of the fitted dot width $\ell_x=\ell_y=\ell=13.13$~nm, corresponding to an orbital energy splitting $\hbar\omega_x=\hbar\omega_y=2.33$~meV, and crosses marking the dot centers. (f) Squared modulus $|\tilde W(\kv)|^2$ of the Fourier transform of $W$. Parameters: $\mu=2.75$~meV, $\ell_{V,x}=\ell_{V,y}=20.2$~nm, $d_V=69.98$~nm, $m=0.19\,m_e$ and $\epsilon_r=11.7$, used throughout. The interdot distance $d_V$ is chosen such that the clean exchange is $J_0=5.0\times10^{-3}~\mu$eV.}
    \label{fig:2Kernels}
\end{figure}
The kernel $W(\textbf{r})$ can be derived in closed form within the Heitler-London (HL) approximation. Within HL, the exchange splitting is the energy difference between the antisymmetric and symmetric two-electron orbital states, $\ket{\Psi_-}$ and $\ket{\Psi_+}$, built from the single-particle orbitals $\phi_1,\phi_2$ localized on the two dots. We here sketch out the approach and the approximations involved but refer the reader to Appendix~\ref{app:linresp} for more details.

Near each dot center the confinement is approximately parabolic, and we treat $\delta V$ in first-order perturbation theory as a state correction to the single-particle orbitals. The perturbed orbital $\phi_i$ is expanded in the harmonic-oscillator eigenstates $\varphi_i^{(n_x,n_y)}$ of $h(\rv)$, where the non-negative integers $n_x,n_y$ count the excitations along the dot's two confinement axes, with coefficients set by the matrix elements of $\delta V$ between the ground state $\varphi_i^{(0,0)}$ and the excited states. For simplicity we restrict the summation to matrix elements with excited states $n_x+n_y\leq2$.

Splitting $H=H_0+\delta V(\rv_1+\Rv,t)+\delta V(\rv_2+\Rv,t)$ [Eq.~\eqref{eq:H_maintext}] and denoting by $J_0$ the HL exchange interaction in the absence of disorder, we can write
\begin{equation}
    J^{\rm HL} = J_0+\delta J_{\rm orb} + \delta J_B + O(\delta V^2),
    \label{eq:Jsplit_maintext}
\end{equation}
where $\delta J_{\rm orb}=\bra{\Psi_-}H_0\ket{\Psi_-}-\bra{\Psi_+}H_0\ket{\Psi_+}-J_0$ is a correction that depends on disorder only implicitly, through the deformed orbitals entering $\ket{\Psi_\pm}$. Due to the product under the integral it also contains second-order corrections which we neglect. The term $\delta J_B=\langle\Psi_-^0|\delta V(\rv_1+\Rv,t)+\delta V(\rv_2+\Rv,t)|\Psi_-^0\rangle-\langle\Psi_+^0|\delta V(\rv_1+\Rv,t)+\delta V(\rv_2+\Rv,t)|\Psi_+^0\rangle$ is the explicit action of $\delta V$ on the disorder-free states and is already linear in $\delta V$. Both channels reduce, to linear order, to a convolution of $\delta V$ with a fixed spatial kernel. The contribution $\delta J_B$ is itself a matrix element of $\delta V$ evaluated in the disorder-free states $|\Psi_\pm^0\rangle$, the symmetric and antisymmetric orbital wavefunctions in the absence of disorder. The same holds for $\delta J_{\rm orb}$ where to linear order, the orbitals are deformed by matrix elements of $\delta V$ between the ground state and the excited states we consider. Combining the integrals yields Eq.~\eqref{eq:delta_J_HeitlerLondon} with the kernel
\begin{equation}
    W=W_B + W_{\rm orb}.
    \label{eq:J_total_kernel_main}
\end{equation}

The first contribution, $\delta J_B=\int d^2rW_B(\boldsymbol r)\delta V(\boldsymbol r+\boldsymbol R)$, has the kernel
\begin{align}
    W_B=\frac{2S_0^2(\rho_1+\rho_2)-4S_0\rho_{12}}{1-S_0^4},
    \label{eq:WB_main}
\end{align}
where $\rho_i=[\varphi_i^{(0,0)}]^2$ are the densities of the disorder-free orbitals of dots $i=1,2$. Within the HL approach these orbitals are not orthogonal, which results in the finite overlap $S_0=\int d^2r\,\rho_{12}$, with the overlap density being $\rho_{12}=\varphi_1^{(0,0)}\varphi_2^{(0,0)}$.

The orbital kernel $W_{\rm orb}=\sum_{i=1,2}\sum_\alpha W_{\alpha i}$ is instead a sum of ten kernels. Each kernel originates from the matrix element of the disorder potential between the ground state and one of the five excited states with $n_x+n_y\leq 2$ for a dot $i=1,2$. Each kernel corresponds to a disorder-induced shift in a parameter $\alpha_i\in\{X_i,Y_i,\ell_{xi},\ell_{yi},\gamma_i\}$ of dot $i$: its position along $x$ and $y$, its two confinement widths, and its shear. Each $W_{\alpha i}(\rv)$ describes how strongly a change of the potential at $\rv$ shifts the parameter $\alpha_i$, weighted by the sensitivity $\partial J_0/\partial\alpha_i$ of the clean exchange to that parameter. Appendix~\ref{app:linresp} defines these parameters explicitly and derives the kernels.

We now consider a symmetric double dot with $\ell_{x1}=\ell_{x2}\equiv\ell_x$ and $\ell_{y1}=\ell_{y2}\equiv\ell_y$, corresponding to $\omega_{x,y}=\hbar/(m\ell_{x,y}^2)$. The dots are displaced by $\pm d/2$ along $y$ and have aligned axes. By symmetry, $x$-shifts $X_i$ and shears $\gamma_i$ do not contribute linearly. For example, shifting dot 1 by $\pm\Delta X_1$ perpendicular to the interdot axis lowers the exchange, so $J_0$ is extremal at $X_1=0$. The remaining six orbital kernels pair into three independent contributions. Together with $W_B$, only four kernels remain. The remaining kernels then read
\begin{subequations}
\begin{align}
    W_d =& -\frac{2\partial_d J_0}{\hbar\omega_y}\left[\Bigl(y-\tfrac d2\Bigr)\rho_1-\Bigl(y+\tfrac d2\Bigr)\rho_2\right],
    \label{eq:Wd_main}\\
    W_{\ell y} =& -\frac{\ell_y\partial_{\ell y} J_0}{4\hbar\omega_y}\sum_{i=1,2}\left[\frac{2\bigl(y+(-1)^id/2\bigr)^2}{\ell_y^2}-1\right]\rho_i,
    \label{eq:Wly_main}\\
    W_{\ell x} =& -\frac{\ell_x\partial_{\ell x} J_0}{4\hbar\omega_x}\left[\frac{2x^2}{\ell_x^2}-1\right](\rho_1+\rho_2).
    \label{eq:Wlx_main}
\end{align}
\end{subequations}
Here, $\partial_dJ_0$ is the derivative with respect to the interdot distance, with the dots kept at $Y_{1,2}=\pm d/2$, and $\partial_{\ell y}J_0$ ($\partial_{\ell x}J_0$) is the derivative with respect to the common width $\ell_y$ ($\ell_x$), i.e., with the widths of both dots changed simultaneously by the same amount. Importantly, all four kernels integrate to zero, $\int d^2r W_\alpha(\rv)=0$ for $\alpha\in\{B,d,\ell y,\ell x\}$, so the exchange interaction is insensitive to a global constant shift and each kernel therefore responds only to spatial variation of $\delta V$.

\subsection{Kernels for a Specific Double-Dot Example}
While our framework is valid for general double-dot confinements, for concreteness we focus here on the potential produced by two inverted Gaussians,
\begin{align}
    V_{\rm conf}(\rv)=-\sum_{i=1,2}\mu\exp\left[-\frac{x^2}{\ell_{V,x}^2}-\frac{\left(y+(-1)^id_V/2\right)^2}{\ell_{V,y}^2}\right].
    \label{eq:Vconf_gauss}
\end{align}
Here, $\mu$ is the depth and $\ell_{V,x}$, $\ell_{V,y}$ are the widths of each Gaussian, and $d_V$ is the distance between their centers. Expanding each Gaussian confinement to second order about its minimum gives $\ell_{x,y}\approx[\hbar^2\ell_{V,x/y}^2/(2m\mu)]^{1/4}$ and $d\approx d_V$. These expressions are approximate because of the influence of the neighboring dot. In practice, we fit a parabola to each minimum of $V_{\rm conf}$ to obtain $d$, $\ell_x$ and $\ell_y$. Apart from the fitted $d$, $\ell_x$, and $\ell_y$, the kernels depend on $\mu$, $\ell_{V,x/y}$, and $d_V$ only indirectly through $J_0$ and its derivatives.

Fig.~\ref{fig:2Kernels} shows (a) the total kernel $W$, (b)--(e) the four contributions of Eqs.~\eqref{eq:WB_main}, \eqref{eq:Wd_main}--\eqref{eq:Wlx_main}, and (f) $|\tilde W(\kv)|^2$, with $\tilde W(\kv)=\int d^2r\,e^{-i\kv\cdot\rv}W(\rv)$, for isotropic dots, $\ell_{V,x}=\ell_{V,y}$.

Each kernel shows how a local perturbation $\delta V>0$ changes the exchange interaction. The kernel $W_B$ describes barrier-height variations, i.e., raising the midpoint potential reduces $J$, whereas raising the dot potentials increases it. The kernel $W_d$ describes shifts of the interdot distance: A perturbation outside the double dot pushes the dots together and thus increases $J$, while a perturbation between the dots pushes them apart and reduces $J$. The kernels $W_{\ell x}$ and $W_{\ell y}$ describe changes in dot size: a perturbation at a dot center widens the orbital, whereas perturbations beside it along $x$ ($y$) compress it and reduce $\ell_x$ ($\ell_y$), thus lowering $J$. All kernels vanish far from the double dot.

In our example, $W_d$ and $W_{\ell y}$ have the largest effect on the exchange and $W_{\ell x}$ the smallest. This can be explained by the Gaussian dependence of the overlap $S_0=e^{-d^2/4\ell_y^2}$ on $d/\ell_y$, which makes $\partial_dJ_0$ and $\partial_{\ell y}J_0$ large. The overlap, however, does not depend on $\ell_x$, so $J_0$ varies only weakly with $\ell_x$. Since $S_0$ and the derivatives of $J_0$ determine the channel weights in $W$, $W_{\ell x}$ contributes least.

Our choice of parameters yields a realistic interdot distance of $d\approx70$~nm and an orbital energy of $\hbar\omega\approx2.33$~meV corresponding to dot widths $\ell_x=\ell_y=13.13\,\rm nm$. We remark that our parameter set ensures physically valid results within the HL approximation even in the presence of simulated disorder and avoids unphysical abrupt sign changes for small interdot distances (See Ref.~\cite{pedersenInfluenceConfiningPotentials2010} or App.~\ref{app:static_disorder_kernel}). As a consequence, the disorder-free exchange $J_0=5.0\times10^{-3}~\mu$eV ($\approx1.2$~MHz) is lower than in typical exchange-based two-qubit gates, where it reaches about $10$--$20$~MHz~\cite{xueQuantumLogicSpin2022a,noiriFastUniversalQuantum2022}, but still lies within the tunable range of Refs.~\cite{undsethWeightfourParityChecks2026,ivlevSparseQubitOperation2026a}. Computing exchange interactions at shorter interdot distances or lower barrier voltages typically requires configuration-interaction or full-configuration-interaction simulations. Despite this limitation, the HL approximation remains useful because it yields closed-form kernels that reveal qualitative trends. In all subsequent plots, we keep $V_{\rm conf}$ fixed and therefore use the kernels shown in Fig.~\ref{fig:2Kernels}.

\section{Exchange-Conveyor Shuttle}
\label{sec:ECS}
The kernel in Fig.~\ref{fig:2Kernels}(a) suggests that the shuttling direction relative to the interdot axis can impact the fidelity of the shuttled two-qubit gates. For longitudinal shuttling in particular, Fig.~\ref{fig:schematic}(b), passing a local quasistatic perturbation induces both positive and negative shifts in the exchange interaction, thus intrinsically refocusing the noise. We study this effect in Sec.~\ref{sec:smooth_protection} for a point-like perturbation. In Secs.~\ref{sec:ECS_narrowing} and \ref{sec:static_disorder} we instead consider spatially extended perturbations of the form
\begin{align}
    \delta V(\rv,t;\mu)=\delta V_{\rm dev}^{(\mu)}(\rv)+\delta V_N(\rv,t;\mu)
    \label{eq:full_disorder}
\end{align}
for a device $\mu$. The static charge disorder $\delta V_{\rm dev}^{(\mu)}$ is a potential landscape that differs between devices but is identical in every shot on a given device. Charge noise $\delta V_N$, by contrast, varies between shots and causes phase fluctuations that motional narrowing averages out.

In Sec.~\ref{sec:ECS_narrowing}, we set $\delta V_{\rm dev}^{(\mu)}=0$, so that $\delta V=\delta V_N$, and omit the device index $\mu$. We then quantify how motional narrowing suppresses the phase variance from spatially extended charge noise. Section~\ref{sec:static_disorder} subsequently considers the impact of device-specific and potentially strong disorder.

\subsection{Protection against Single Perturbations}
\label{sec:smooth_protection}
To build intuition, we first consider a single local perturbation,
\begin{align}
    \delta V(\rv,t)=A\beta(t)\delta(\rv-\rv_N)
    \label{eq:single_perturbation}
\end{align}
at position $\rv_N=(x_N,y_N)$. Here, $A$ sets its strength, while the dimensionless stochastic variable $\beta(t)$ describes its temporal fluctuations.

\subsubsection{Quasistatic Perturbation}\label{sec:single_qs}
Before including explicit time dependence during a two-qubit gate, we consider the low-frequency, quasistatic noise, neglecting the time dependence of the noise source during each shuttling event and setting $\beta(t)=1$. 

The double dot is shuttled at constant velocity $v$, either perpendicular to the interdot axis, $\Rv(t)=vt\xhat$ (transversal shuttling), or along it, $\Rv(t)=vt\yhat$ (longitudinal shuttling), with $\xhat,\yhat$ the unit vectors along the respective axes. Inserting $\delta V$ into Eq.~\eqref{eq:delta_J_HeitlerLondon} gives the exchange response along the trajectory,
\begin{align}
    \delta J(\Rv(t))=AW\left(\rv_N-\Rv(t)\right).
    \label{eq:single_perturbation_response}
\end{align}
Substituting $x=x_N-vt$, the phase accumulated during a shuttling time $T$ along $x$ is
\begin{equation}
    \delta\Phi_{{\rm sh},x}=\frac{1}{\hbar}\int_0^Tdt\,\delta J(vt\xhat)=\frac{A}{\hbar v}\int_{x_N-vT}^{x_N}dx\,W(x,y_N),
    \label{eq:accumulated_phase_single_perturbation_quasistatic_x}
\end{equation}
and analogously for $\delta\Phi_{{\rm sh},y}$, with $W(x_N,y)$ integrated over $y$ from $y_N-vT$ to $y_N$. We further assume the double dot approaches the perturbation head-on and passes it completely. Since $W$ is negligible when the perturbation is far ahead or behind, the integration limits can be extended to $\pm\infty$. One can define far via the kernel widths $L_x$ and $L_y$, outside which $|W|$ remains below $\varepsilon$ of its maximum. For $\varepsilon=10^{-4}$, our confinement gives $L_x\approx81$~nm $\approx6.2\,\ell_x$ and $L_y\approx158$~nm $\approx d+6.7\,\ell_y$.

The accumulated phase is therefore set by the line integral of $W$ along the trajectory in the co-moving frame, at fixed transverse offset, and scales as $1/v$ through the time spent near the perturbation. Within the regime where extending the integration limits to $\pm\infty$ is valid, this gives
\begin{subequations}
\begin{align}
    \delta\Phi_{{\rm sh},x}&=\frac{A}{\hbar v}\int_{-\infty}^{\infty}dx\sum_{\alpha=B,d,\ell y}W_\alpha(x,y_N),\\
    \delta\Phi_{{\rm sh},y}&=\frac{A}{\hbar v}\int_{-\infty}^{\infty}dy\,W_{\ell x}(x_N,y).
\end{align}
\label{eq:phase_single_extended}
\end{subequations}
Here we used that, for arbitrary $x_N$ and $y_N$, the line integral of $W_{\ell x}$ along $x$, and those of $W_B$, $W_d$, and $W_{\ell y}$ along $y$, vanish. Thus only the remaining kernels contribute to the accumulated phase.

Each vanishing integral reflects equal positive and negative contributions of the kernel along the shuttling direction. For transversal shuttling, the perturbation successively squeezes, widens, and squeezes the dots along $x$ [Fig.~\ref{fig:2Kernels}(e)]. The positive and negative contributions cancel exactly, so $W_{\ell x}$ does not contribute to $\delta\Phi_{{\rm sh},x}$.

Longitudinal shuttling exhibits the same intrinsic refocusing in three of the four channels. As the perturbation passes the first dot, barrier, and second dot, it effectively lowers, raises, and lowers the barrier [Fig.~\ref{fig:2Kernels}(b)]. It also induces opposite shifts of the two dot positions [Fig.~\ref{fig:2Kernels}(c)] and successively squeezes, widens, and squeezes each dot along $y$ [Fig.~\ref{fig:2Kernels}(d)]. In each case, the positive and negative phase contributions are equal, so over- and under-rotations refocus intrinsically.
For longitudinal shuttling, only $W_{\ell x}$ contributes to the infidelity. Although its effect depends on the perturbation position, it is expected to be weaker on average than the other $W_B$, $W_d$, and $W_{\ell y}$ contributions in transversal shuttling. Its peak amplitude is about seven times smaller than those of $W_d$ and $W_{\ell y}$ and about three times smaller than that of $W_B$ [Fig.~\ref{fig:2Kernels}(b)--(e)], because $S_0$, and hence $J_0$, depends exponentially on $d$ and $\ell_y$ but not on $\ell_x$ (Sec.~\ref{sec:kernels}).

We therefore view this intrinsic refocusing as protection against local perturbations. It is exact only when the dots fully pass the perturbation; sources near the trajectory boundaries are sampled only partially and leave residual errors. These boundary effects diminish at higher velocity and over longer shuttling distances.

Crucially, this protection acts on each perturbation individually within a single shot and does not rely on averaging over many noise sources. Spatial averaging over multiple perturbations provides an additional suppression mechanism, which we discuss in Sec.~\ref{sec:phase_continuous}.

Although we modeled the quasistatic perturbation as a point-like $\delta$ function, the cancellation is more general and holds for any disorder that is frozen in time, as long as it can be treated in linear response. Within the assumption that $\delta J$ is linear in $\delta V$, a localized perturbation of finite extent can be viewed as a superposition of point perturbations, each of which self-refocuses individually, provided the double dot again starts and ends far enough away that the perturbation does not affect the exchange at either end. This requires the trap-spin coupling to decay sufficiently fast with distance. In practice, charge noise is often modeled by screened charge traps~\cite{rojas-ariasSpatialNoiseCorrelations2023,Kpa2023}, whose faster spatial decay than unscreened traps also yields better agreement with experiment~\cite{shehataModelingSemiconductorSpin2023}.

\subsubsection{Finite Temporal Correlations}\label{sec:single_temporal}
We now include temporal correlations. We take $\beta(t)$ to be a stationary process with zero mean, $\langle\beta(t)\rangle=0$, and two-point correlator $\langle\beta(t)\beta(t')\rangle=c^{\rm t}(|t-t'|)$, normalized as $c^{\rm t}(0)=\langle\beta^2\rangle=1$ such that $A$ is the root-mean-square amplitude of the perturbation. Here $\langle\cdot\rangle$ denotes the average over noise realizations, i.e., over repeated shots of the experiment.

Since $\langle\beta(t)\rangle=0$, the mean accumulated phase vanishes, leaving its variance as the relevant quantity. Averaging over noise realizations replaces $\beta(t)\beta(t')$ by the stationary correlator $c^{\rm t}(|t-t'|)$. Changing variables from time to position along the trajectory, $x=x_N-vt$, and extending the integration limits as above, we obtain
\begin{equation}
    \begin{aligned}
    \langle\delta\Phi_{{\rm sh},x}^2\rangle={}&\frac{A^2}{\hbar^2v^2}\int dx\,dx'\,c^{\rm t}\left(\frac{|x-x'|}{v}\right)\\
    &\times W(x,y_N)W(x',y_N),
    \end{aligned}
    \label{eq:var_single_temporal}
\end{equation}
and analogously for $\langle\delta\Phi_{{\rm sh},y}^2\rangle$. If $c^{\rm t}\approx1$ during the passage, the double integral reduces to the square of the line integral in Eq.~\eqref{eq:accumulated_phase_single_perturbation_quasistatic_x}, and we recover the quasistatic result. More generally, however, $c^{\rm t}$ decays during the passage, so the perturbation can change amplitude and sign while sampling different regions of a kernel. The quasistatic intrinsic refocusing then breaks down and over- and under-rotations from a single kernel $W_\alpha$ ($\alpha=B,d,\ell y,\ell x$) no longer cancel exactly, and all kernels contribute to the accumulated phase. 

For a single perturbation, a natural noise source is a two-level fluctuator producing random telegraph noise~\cite{Schriefl2006,Kpa2023}. We take $\beta(t)=\pm1$ with $c^{\rm t}(\tau)=e^{-|\tau|/\tau_c},$
where $\tau_c$ is the correlation time. Intrinsic refocusing then depends on the ratio of $\tau_c$ to the passage time $t_{\rm pass}=L_\alpha/v$, with $\alpha=x$ or $y$. Since $W(x,y_N)W(x',y_N)$ is negligible for $|x-x'|\gtrsim L_x$, only $|\tau|\lesssim t_{\rm pass}$ contribute. For $t_{\rm pass}\ll\tau_c$ we can expand $c^{\rm t}(\tau)=1-|\tau|/\tau_c+O(\tau^2/\tau_c^2)$ and, using $|x-x'|/v\tau_c=\tfrac{t_{\rm pass}}{\tau_c}|x-x'|/L_x$, we obtain
\begin{equation}
    \begin{aligned}
    \langle\delta\Phi_{{\rm sh},x}^2\rangle\approx{}&\frac{A^2}{\hbar^2v^2}\bigg\{\Big[\int dx\,W(x,y_N)\Big]^2\\
    &-\frac{t_{\rm pass}}{\tau_c}\int dx\,dx'\,\frac{|x-x'|}{L_x}\\
    &\times W(x,y_N)W(x',y_N)\bigg\},
    \end{aligned}
    \label{eq:RTN_fast}
\end{equation}
and analogously for $\langle\delta\Phi_{{\rm sh},y}^2\rangle$ with $L_y$. The first term is the square of the quasistatic result and contains only the kernels without vanishing line integral. All kernels contribute to the second term. Since $|x-x'|/L_x\lesssim1$ wherever the integrand is non-negligible, the double integral is at most of order $[\int dx|W(x,y_N)|]^2$. The remaining contribution of these kernels is therefore suppressed by $t_{\rm pass}/\tau_c$, which is proportional to the probability that the fluctuator switches during the passage. Higher-order terms scale with higher powers of $t_{\rm pass}/\tau_c$. The intrinsic refocusing thus re-emerges when the passage time is shorter than the typical switching time, $t_{\rm pass}\ll\tau_c$. In the opposite limit, $t_{\rm pass}\gg\tau_c$, this approximation no longer holds and the phase variance needs to be computed from Eq.~\eqref{eq:var_single_temporal}. The fluctuator then switches many times during the passage, and all kernels contribute. These fast fluctuations also average out in time for a stationary double dot, so shuttling provides no additional benefit in this limit. For $L_y\approx158$~nm and a moderate shuttling velocity of $10\,\mathrm{nm/ns}$, the passage time is $t_{\rm pass}\approx16\,\mathrm{ns}$.

\subsection{Infidelity Suppression via Motional Narrowing}
\label{sec:ECS_narrowing}
To quantify the suppression of the phase variance in the shuttled protocol, we extend the analysis from a single perturbation to spatially extended charge noise $\delta V(\rv,t)$. The noise fluctuates in space and time, so $\delta J(\Rv,t)$ in Eq.~\eqref{eq:delta_J_HeitlerLondon} becomes a stochastic field of the center-of-mass position and time.

\subsubsection{Spatially Extended Charge Noise Model}
\label{sec:disorder_fields}
\begin{figure}
    \centering
    \includegraphics[width=1\linewidth]{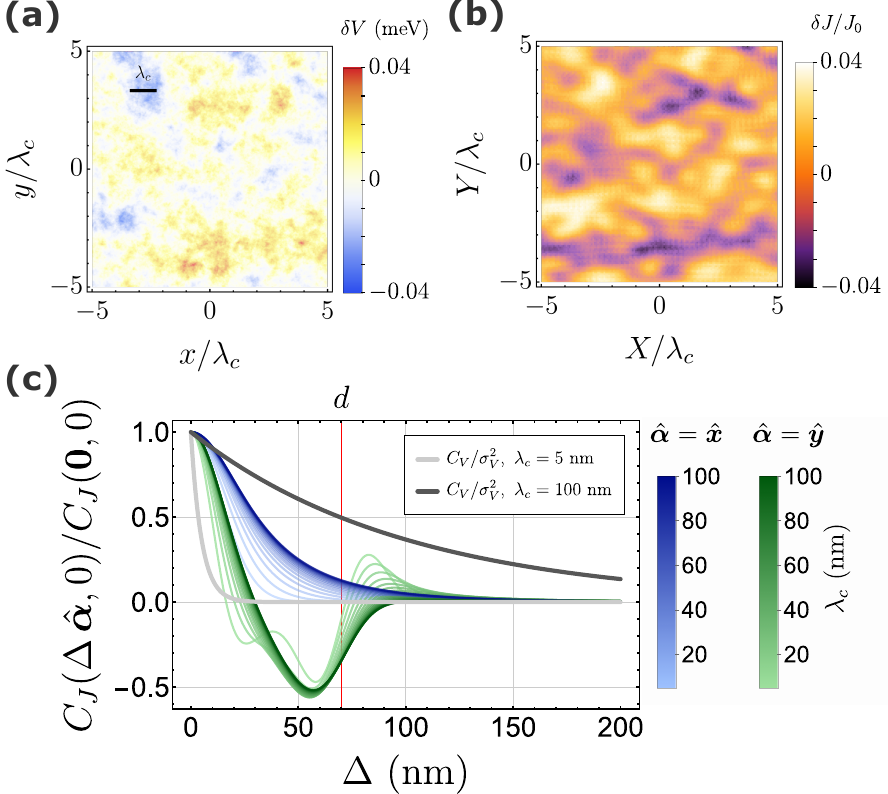}
    \caption{(a) Snapshot of disorder $\delta V(\rv)$ with OU autocorrelation in space, $\lambda_c=30$~nm, and $\sigma_V=0.01$~meV, and (b) the resulting relative change of the exchange, $\delta J(\Rv)/J_0$, computed numerically within the HL approximation as a function of the center-of-mass position $\Rv=(X,Y)$. (c) Normalized exchange correlator $C_J(\Delta\,\ahat,0)/C_J(\boldsymbol 0,0)$ [Eq.~\eqref{eq:C_J}] for lags $\Delta\,\ahat$ of length $\Delta$ along $\ahat=\xhat$ [$\yhat$] in blue [green], for $\lambda_c$ between 5 and 100~nm (light to dark). Gray lines show the normalized disorder correlator $C_V(\Delta)/\sigma_V^2$ for $\lambda_c=5$~nm (light) and $100$~nm (dark), and the vertical line marks lags equal to the interdot distance, $\Delta=d$.}
    \label{fig:3Exchange_Correlations}
\end{figure}
We assume separable spatial and temporal correlations, $\langle\delta V(\rv,t)\delta V(\rv',t')\rangle=C_V(|\rv-\rv'|)c^{\rm t}(t-t')$, where $C_V$ is the spatial two-point correlator and $c^{\rm t}$ the normalized temporal two-point correlator, $c^{\rm t}(0)=1$. The variance of $\delta V$ is contained entirely in $C_V$. The Fourier transform of $c^{\rm t}$ is the noise spectrum $s^{\rm t}(\omega)$ (Appendix~\ref{app:fourier}). Experiments typically observe $1/f$ charge noise~\cite{yonedaQuantumdotSpinQubit2018,connorsChargenoiseSpectroscopySi2022}, so we use a $1/f$ spectrum between an infrared cutoff $\omega_{\rm ir}$ and an ultraviolet cutoff $\omega_{\rm uv}$ [Eq.~\eqref{eq:1overf_spectrum}]. Such a spectrum can arise from an ensemble of two-level fluctuators with a broad distribution of switching times $\tau_c$~\cite{Schriefl2006,Kpa2023}. At a given velocity, only fluctuators with $\tau_c\gg t_{\rm pass}$ retain the intrinsic refocusing discussed in Sec.~\ref{sec:single_qs}.

For the spatial correlations, we assume that the correlation between two points depends only on their distance. Thus $C_V$ is isotropic and its statistics uniform throughout the device. Unlike $c^{\rm t}$, it is not normalized, and we define $C_V(0)=\sigma_V^2=\langle\delta V(\rv,t)^2\rangle$. Its Fourier transform is the spatial spectrum $S_V(\kv)$, which depends only on $k=|\kv|$ (Appendix~\ref{app:fourier}). We consider Ornstein-Uhlenbeck (OU) disorder, $C_V(r)=\sigma_V^2e^{-r/\lambda_c}$, with spectrum $S_V(k)=2\pi\sigma_V^2\lambda_c^2/\left(1+\lambda_c^2k^2\right)^{3/2}$. Here $\lambda_c$ is the spatial correlation length, defined by $C_V(\lambda_c)/C_V(0)=1/e$. We also analyze disorder with Gaussian autocorrelation functions in Appendix~\ref{app:gaussian}. 
The two spectra lead to qualitatively different results in some regimes, which we point out below.

Fig.~\ref{fig:3Exchange_Correlations}(a) shows a realization of the disorder field $\delta V(\rv,t)$ at a fixed time. Fig.~\ref{fig:3Exchange_Correlations}(b) shows the corresponding relative change of the exchange interaction in the quasistatic limit, $\delta J(\Rv)/J_0$, computed numerically in the HL approximation for a double dot displaced to the center-of-mass position $\Rv$. To generate the disorder field, we extend the Fourier filter method~\cite{kawakamiGateFidelityCoherence2016,yangAchievingHighfidelitySinglequbit2019,koskiStrongPhotonCoupling2020}, where we filter Gaussian white noise on a grid with $\sqrt{S_V(k)}$ in Fourier space and rescale the result to variance $\sigma_V^2$, to two dimensions. At each $\Rv$, we locate the two minima of $V_{\rm conf}+\delta V$ and fit the local curvature to obtain the dot centers, widths, and principal axes. We then evaluate the HL exchange interaction numerically using the corresponding anisotropic Gaussian orbitals and using a finite-difference method on a local grid around the expected position of the double well. We also use this method to verify the kernel theory in Appendix~\ref{app:gaussian}.

For a disorder field with isotropic spectrum $S_V(k)$, inserting Eq.~\eqref{eq:delta_J_HeitlerLondon} gives the two-point correlator of the exchange interaction at center-of-mass positions $\Rv$ and $\Rv'$ and times $t$ and $t'$,
\begin{equation}
    \begin{aligned}
    C_J&(\Rv-\Rv',t-t')=\langle\delta J(\Rv,t)\delta J(\Rv',t')\rangle\\
    &=c^{\rm t}(t-t')\int\frac{d^2k}{(2\pi)^2}S_V(k)\left|\tilde W(\kv)\right|^2e^{i\kv\cdot(\Rv-\Rv')}.
    \end{aligned}
    \label{eq:C_J}
\end{equation}
Its zero-lag value, $\sigma_J^2=C_J(\boldsymbol 0,0)$, is the exchange interaction variance of the stationary double dot. In linear response, $\sigma_J\propto\sigma_V$, but the exchange interaction variance also depends on the correlation length $\lambda_c$ (see Appendix~\ref{app:gaussian}). Since $C_J\propto c^{\rm t}(t-t')$, the temporal correlations of $\delta V$ carry over unchanged. The spatial correlations are renormalized by the double-dot wavefunction, with each Fourier component of $S_V(k)$ weighted by $|\tilde W(\kv)|^2$ [Fig.~\ref{fig:2Kernels}(f)]. Long-wavelength disorder is suppressed because $\tilde W(\boldsymbol 0)=\int d^2rW(\rv)=0$, so a uniform potential shift does not change the exchange interaction. Wavelengths much shorter than the dot size are suppressed because the Gaussian orbitals average them out. Since $\tilde W$ is anisotropic [Fig.~\ref{fig:2Kernels}(f)], $C_J$ depends on the direction of $\Rv-\Rv'$, even though the disorder itself is isotropic.

Fig.~\ref{fig:3Exchange_Correlations}(c) shows the normalized two-point correlator $C_J(\Delta\,\ahat,0)/C_J(\boldsymbol 0,0)$ for disorder with OU autocorrelations, for lags $\Delta$ along $\ahat=\xhat,\yhat$ and varying correlation lengths $\lambda_c$ of $\delta V$. Along $x$, i.e., for transversal shuttling, the Gaussian orbitals smooth the exchange correlator at short lags, after which it decays exponentially, although more slowly for larger $\lambda_c$. Along $y$, i.e., for longitudinal shuttling, it becomes anticorrelated and then correlated again. This behavior reflects the kernel in Fig.~\ref{fig:2Kernels}(a). A positive bump in the disorder near a dot increases $J$, whereas the same bump in the barrier region between the dots decreases it, and vice versa for negative bumps. Consequently, shifting disorder from a dot into the barrier reverses its impact. The kernel is negative throughout the barrier region and has pronounced minima on the inner sides of the dots. For very small $\lambda_c$ ($\sim5$~nm), the correlator resolves these two minima as separate dips in the anticorrelation.

\subsubsection{Shuttled Phase Variance}
\label{sec:phase_continuous}
\begin{figure}
    \centering
    \includegraphics[width=1\linewidth]{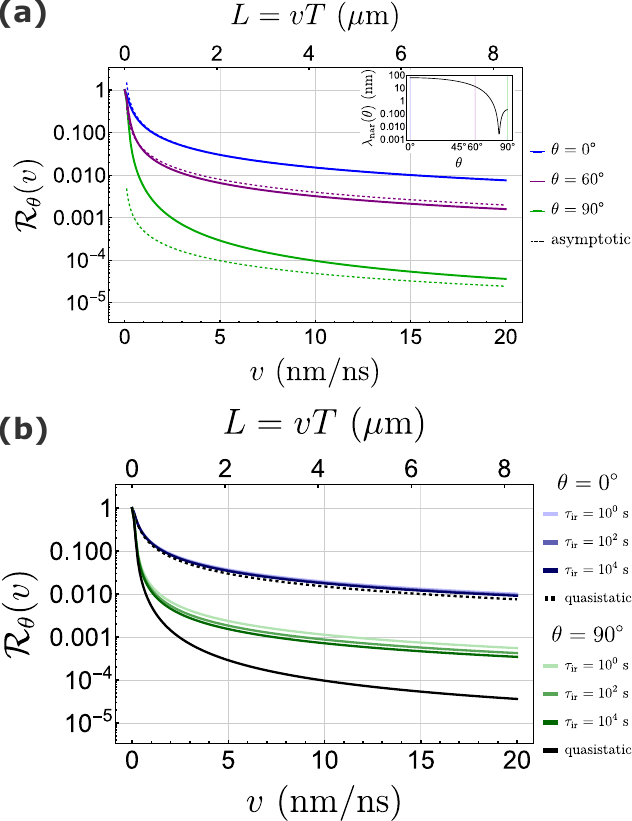}
    \caption{(a) Phase variance suppression factor $\mathcal R_\theta(v)$ [Eq.~\eqref{eq:ratio_def}] versus velocity $v$ for quasistatic OU disorder with $\lambda_c=30$~nm and fixed gate time $T\approx414$~ns ($J_0T/\hbar=\pi$), for $\theta=0$ (blue, transversal shuttling), $60^\circ$ (purple) and $90^\circ$ (green, longitudinal shuttling). The top axis gives the traversed distance $L=vT$, and dashed lines show the asymptotic limit of Eq.~\eqref{eq:narrowing_ratio}. Inset: narrowing length $\lambda_{\rm nar}(\theta)$ [Eq.~\eqref{eq:narrowing_length}]. (b) $\mathcal R_0(v)$ [$\mathcal R_{\pi/2}(v)$] in blue [green] for $1/f$ noise [Eq.~\eqref{eq:1overf_spectrum}] with $\omega_{\rm uv}=2\pi\times10$~GHz and $\tau_{\rm ir}=2\pi/\omega_{\rm ir}$ from $10^{0}$~s (light) to $10^{4}$~s (dark), compared with the quasistatic result in black dashed [solid]. We note that the overall amplitude of noise does not matter for $\mathcal R$, which is the improvement due to shuttling.}
    \label{fig:4Motional_Narrowing_In_Exchange}
\end{figure}
We compare the phase variance of a shuttled double dot with that of a stationary one with the same gate time $T$ through the ratio $\mathcal R$ of Eq.~\eqref{eq:ratio_def}. The shuttled double dot starts at $\Rv_0$ and moves at constant velocity $v$ along the in-plane direction $\boldsymbol n=(\cos\theta,\sin\theta)$, $\Rv(t)=\Rv_0+vt\boldsymbol n$ and the traversed distance is $L=vT$. Transversal shuttling [Fig.~\ref{fig:schematic}(a)] corresponds to $\theta=0$ and longitudinal shuttling [Fig.~\ref{fig:schematic}(b)] to $\theta=\pi/2$. The random contribution to the exchange phase during a single shuttling event is
\begin{align}
    \delta\Phi_{\rm sh}(\theta)=\frac{1}{\hbar}\int_0^Tdt\,\delta J(\Rv_0+vt\boldsymbol n,t),
    \label{eq:dPhi_theta}
\end{align}
with $\delta J(\Rv,t)$ from Eq.~\eqref{eq:delta_J_HeitlerLondon}, while the single-shot phase fluctuation of the stationary double dot, $\delta\Phi_{\rm st}$, follows by setting $v=0$. Since $\langle\delta V\rangle=0$, the mean phase fluctuation vanishes within linear response, $\langle\delta\Phi_{\rm sh}(\theta)\rangle=0$. Using Eq.~\eqref{eq:C_J}, its variance becomes
\begin{align}
    \langle\delta\Phi_{\rm sh}(\theta)^2\rangle=&\frac{1}{\hbar^2}\int_0^Tdt\int_0^Tdt'C_J\big(v(t-t')\boldsymbol n,t-t'\big)\nonumber\\
    =&\frac{T^2}{\hbar^2}\int\frac{d^2k}{(2\pi)^2}S_V(k)|\tilde W(\kv)|^2F_T(\kv),
    \label{eq:phase_variance_theta}
\end{align}
which is independent of $\Rv_0$ because the disorder has the same statistical properties throughout the device. Here we introduced
\begin{align}
    F_T(\kv)=\int\frac{d\omega}{2\pi}s^{\rm t}(\omega)\operatorname{sinc}^2\left[\frac{(\omega-v\kv\cdot\boldsymbol n)T}{2}\right],
    \label{eq:filter_function}
\end{align}
with $\operatorname{sinc}x=\sin x/x$, which also depends on $v$ and $\theta$. Since the double dot moves with velocity $v$, it sees a disorder component with wavevector $\kv$ shifted in frequency by $v\kv\cdot\boldsymbol n$. A quasistatic component, $\omega=0$, for example appears to oscillate at $v\kv\cdot\boldsymbol n$. More generally, a component contributes efficiently to the phase variance if $\omega\approx v\kv\cdot\boldsymbol n$, where the $\operatorname{sinc}^2$ term in Eq.~\eqref{eq:filter_function} peaks. Its temporal fluctuation then compensates the motion, making it appear static to the double dot.

While $\mathcal R$ depends on several parameters such as the autocorrelation functions of the disorder, its correlation length $\lambda_c$, the double dot geometry, and the gate time $T$ we make the choice to fix these parameters and denote the ratio as $\mathcal R_\theta (v)$.

\subsubsection{Quasistatic Noise}\label{sec:quasistatic_noise}
We first consider the quasistatic limit, $c^{\rm t}\equiv1$ and $s^{\rm t}(\omega)=2\pi\delta(\omega)$. The function $F_T$ then becomes $F_T(\kv)=\operatorname{sinc}^2(k_\parallel L/2)$, with $k_\parallel=\kv\cdot\boldsymbol n$ the wavevector component along the shuttling direction. At $v=0$, $F_T\equiv1$, which gives the stationary phase variance $\langle\delta\Phi_{\rm st}^2\rangle=\sigma_J^2T^2/\hbar^2$. In the long-distance limit, where $L$ greatly exceeds the range of $C_J$ along $\boldsymbol n$, $F_T$ is sharply peaked at $k_\parallel=0$, with $F_T(\kv)\sim(2\pi/L)\delta(k_\parallel)$, and
\begin{align}
    \mathcal R_\theta(v)\overset{L\to\infty}{\sim}\frac{\lambda_{\rm nar}(\theta)}{vT}=\frac{\lambda_{\rm nar}(\theta)}{L},
    \label{eq:narrowing_ratio}
\end{align}
with the narrowing length
\begin{equation}
    \begin{aligned}
    \lambda_{\rm nar}(\theta)=&\frac{1}{\sigma_J^2}\int\frac{dk_\perp}{2\pi}S_V(|k_\perp|)\big|\tilde W(k_\perp\boldsymbol n_\perp)\big|^2\\
    =&\frac{1}{\sigma_J^2}\int_{-\infty}^{\infty}ds\,C_J(s\boldsymbol n,0),
    \end{aligned}
    \label{eq:narrowing_length}
\end{equation}
and $\boldsymbol n_\perp=(-\sin\theta,\cos\theta)^T$.
The narrowing length determines how efficiently the protocol averages the noise. The trajectory effectively splits into $L/\lambda_{\rm nar}(\theta)$ statistically independent segments whose random phase contributions average out, i.e., motional narrowing. In general, $ \lambda_{\rm nar}$ differs from the disorder correlation length $\lambda_c$. The double dot responds differently to different disorder wavelengths, so $\lambda_{\rm nar}(\theta)$ is set by the disorder spectrum filtered through the kernel. Because $\tilde W$ is anisotropic, it also depends on the shuttling direction. Only Fourier components with $k_\parallel=0$ contribute to the narrowing length, corresponding to disorder that does not vary along the trajectory. This is the same suppression found for single perturbations in Sec.~\ref{sec:smooth_protection}. A Fourier component $\tilde W_\alpha(\kv)$ at $k_\parallel=0$ is determined by the line integrals of $W_\alpha$ along the shuttling direction, so the vanishing line integrals found there correspond to vanishing Fourier components at $k_\parallel=0$. Therefore, only $W_B$, $W_d$ and $W_{\ell y}$ contribute to $\lambda_{\rm nar}(0)$, while only $W_{\ell x}$ contributes to $\lambda_{\rm nar}(\pi/2)$.

Fig.~\ref{fig:4Motional_Narrowing_In_Exchange}(a) shows the ratio $\mathcal R_\theta(v)$ of Eq.~\eqref{eq:ratio_def} for quasistatic OU disorder with $\lambda_c=30$~nm. We show $\mathcal R_\theta(v)$ against the velocity $v$ for transversal ($\theta=0$), longitudinal ($\theta=\pi/2$) and an intermediate ($\theta=60^\circ$) shuttling direction. The gate time is fixed by $J_0T/\hbar=\pi$, the condition for a conditional-$Z$ gate~\cite{meunierEfficientControlledphaseGate2011}, which gives $T\approx414$~ns, so increasing $v$ increases the traversed distance $L=vT$ (top axis). The dashed lines show the asymptotic limit of Eq.~\eqref{eq:narrowing_ratio}, with $\lambda_{\rm nar}(0)=62.7$~nm, $\lambda_{\rm nar}(60^\circ)=13.0$~nm and $\lambda_{\rm nar}(\pi/2)=0.20$~nm. All directions share the same $1/L$ scaling from spatial averaging over many noise sources, whereas the intrinsic self-refocusing of individual noise sources enters through the prefactor: since $\lambda_{\rm nar}$ is normalized by $\sigma_J^2$ [Eq.~\eqref{eq:narrowing_length}], a small net over- and under-rotation per passed noise source, compared with the exchange fluctuations of a stationary double dot, shows up as a short narrowing length. Over a few micrometers, shuttling thus suppresses the phase variance in the exchange channel, and with it the infidelity [Eq.~\eqref{eq:infidelity}], by about two orders of magnitude for transversal and about four orders of magnitude for longitudinal shuttling. The narrowing length for longitudinal shuttling is well below the dot size, which enhances the fidelity of this protocol. This enhancement is a result of the anticorrelation of the exchange along $y$ [Fig.~\ref{fig:3Exchange_Correlations}(c)]: positive and negative parts of $C_J(s\yhat,0)$ nearly cancel in Eq.~\eqref{eq:narrowing_length}. Equivalently, only the smallest kernel, $W_{\ell x}$, contributes, which is the statistical counterpart of the intrinsic protection of Sec.~\ref{sec:smooth_protection}.

For a single shuttled spin, motional narrowing is set by the correlation length $\lambda_c$ of the noise sources, and the corresponding narrowing length grows linearly with it~\cite{langrockBlueprintScalableSpin2023}. Here, $\lambda_{\rm nar}$ instead saturates at large $\lambda_c$. For OU disorder and $\lambda_c\to\infty$ it converges to $\lambda_{\rm nar}(0)=86.9$~nm, $\lambda_{\rm nar}(60^\circ)=12.7$~nm and $\lambda_{\rm nar}(\pi/2)=0.17$~nm. The narrowing length is thus primarily determined by the double-dot geometry, which can be engineered, unlike the length scales of the noise sources. Consequently, more than tripling the correlation length to $\lambda_c=100$~nm yields one (two) orders of magnitude of suppression at similar distances, $0.9$ ($10.7$)~$\mu$m for transversal and $0.145$ ($0.7$)~$\mu$m for longitudinal shuttling (cf.\ Table~\ref{tab:summary}). For disorder with a Gaussian autocorrelation function, in contrast, we find $\lambda_{\rm nar}\propto\lambda_c$ at large $\lambda_c$, but the exchange fluctuations $\sigma_J$ also decrease faster with $\lambda_c$ (Appendix~\ref{app:gaussian}).

The inset of Fig.~\ref{fig:4Motional_Narrowing_In_Exchange}(a) shows $\lambda_{\rm nar}(\theta)$ for all intermediate angles. The narrowing length decreases from $\theta=0$ towards a sharp minimum at $\theta\approx82^\circ$, where $\lambda_{\rm nar}\approx2.5\times10^{-3}$~nm, suggesting two more orders of suppression in the phase variance relative to longitudinal shuttling. Because this minimum is sensitive to the angle and to the double-dot geometry, we do not explore it further. Moreover, the inset assumes the same kernel for every $\theta$, i.e., a double dot moved continuously along $\boldsymbol n$ without being reshaped. Since the interdot distance grows with the lag, this minimum might be challenging to exploit experimentally.

\subsubsection{$1/f$ Noise}\label{sec:1overf}
The intrinsic protection of Sec.~\ref{sec:smooth_protection} relies on quasistatic noise and fails once the noise fluctuates while the double dot passes it. Fig.~\ref{fig:4Motional_Narrowing_In_Exchange}(b) shows $\mathcal R_\theta(v)$ for transversal and longitudinal shuttling with the $1/f$ noise of Eq.~\eqref{eq:1overf_spectrum}, for an ultraviolet cutoff $\omega_{\rm uv}=2\pi\times10$~GHz and different infrared cutoffs $\omega_{\rm ir}=2\pi/\tau_{\rm ir}$, at the same gate time $T$ as in panel (a). Here the reference is a double dot at rest subject to the same $1/f$ noise, i.e., Eq.~\eqref{eq:phase_variance_theta} at $v=0$. Its phase variance is smaller than $\sigma_J^2T^2/\hbar^2$, since noise that fluctuates faster than the gate time already partially averages out at rest. The ratio thus only captures the additional suppression due to the motion. The black dashed ($\theta=0$) and solid ($\theta=\pi/2$) curves show the quasistatic results for comparison. The cutoff $\tau_{\rm ir}$ is typically determined by the longest time scale of the experiment. Increasing $\tau_{\rm ir}$ extends the spectrum to lower frequencies, so that a larger fraction of the noise is slow compared with the gate time, and the results approach the quasistatic limit. Since $\mathcal R$ is a ratio of phase variances, it does not depend on the overall noise amplitude, so normalizing the spectrum to $c^{\rm t}(0)=1$ does not affect this trend. Transversal shuttling is only weakly affected. Longitudinal shuttling, in contrast, is well protected against quasistatic noise because of the cancellation within the kernels, and it is therefore the most sensitive to faster fluctuations. For the shortest $\tau_{\rm ir}$ shown, its phase variance at $L\approx6~\mu$m exceeds the quasistatic value by more than an order of magnitude, while still remaining below that of transversal shuttling. Hence, for longitudinal shuttling, the protocol is limited mainly by the fast components of the noise rather than by its quasistatic part.

\subsubsection{Experimental Realization}

In Fig.~\ref{fig:4Motional_Narrowing_In_Exchange} we considered velocities up to $20\,\rm nm/ns$, while coherent single-spin shuttling has been demonstrated at around $50\,\rm nm/ns$ for electrons in silicon~\cite{DeSmet2025} and $23\,\rm nm/ns$ for holes in germanium~\cite{ademiDistributingEntanglementSemiconductor2026}. At fixed velocity, the averaging length $L=vT$ can also be increased by lowering $J_0$, which lengthens the gate time if the total exchange phase is held fixed. Large velocities are nevertheless preferable for shorter gate times. Additionally, shuttling fast keeps the local disorder quasistatic during the passing of the double dot, so that the vanishing line integrals of the kernels remain effective as discussed in Sec.~\ref{sec:smooth_protection}.

Transversal shuttling can be implemented with two shuttling lanes running in parallel, for which we propose possible gate layouts in Appendix~\ref{app:individual_control}. Longitudinal shuttling instead requires both dots to move within a single lane while keeping their separation and the barrier between them fixed. This could be achieved with a six- or eight-phase conveyor, in which each period of the traveling potential spans six or eight top gates, each driven by its own phase-shifted oscillating signal, going beyond the four-phase conveyors typically used in experiments~\cite{langrockBlueprintScalableSpin2023,Struck2024,Seidler2022,ademiDistributingEntanglementSemiconductor2026}. Adding extra tones, i.e., higher harmonics, to the oscillating gate voltages~\cite{DeSmet2025} then shapes each period into a double well that is carried along the lane.

Alternatively, using two shuttling lanes as in the transversal protocol [Fig.~\ref{fig:schematic}(a)] but with individual control of the two shuttling lanes (Appendix~\ref{app:individual_control}), one dot can lag behind the other, mimicking a diagonal shuttling protocol where $\theta\neq 0^\circ,90^\circ$. Angles close to $90^\circ$, however, require a large lag, which strongly increases the interdot distance and makes a finite exchange hard to reach.

\subsubsection{Other Noise Sources}
Our analysis accounts only for noise in the exchange, while the total infidelity also contains other contributions, for example from fluctuations of the single-qubit Zeeman energies or systematic errors, such as SWAP errors in pulsed controlled-phase gates~\cite{russHighfidelityQuantumGates2018,xueQuantumLogicSpin2022a}. To lowest order, single-qubit dephasing adds to the exchange contribution, since it commutes with the $Z_1Z_2$ evolution as long as no single-qubit driving takes place simultaneously and the quantization axes of the two spins do not differ strongly~\cite{polatPulseShapingUltrafast2026}. Because $Z_1$, $Z_2$ and $Z_1Z_2$ commute, motional narrowing of single-qubit dephasing known for shuttled spins~\cite{mortemousqueEnhancedSpinCoherence2021,krzywda2026coherenceprotectionmobilespin,langrockBlueprintScalableSpin2023,Struck2024} also persists while the exchange is on. Importantly, our protocol does not require the echo pulses that decoupled CZ gates use to refocus single-qubit noise~\cite{watsonProgrammableTwoqubitQuantum2018,philipsUniversalControlSixqubit2022,undsethWeightfourParityChecks2026,ivlevSparseQubitOperation2026a}, for which the exchange is temporarily switched off halfway through the gate. Shuttling instead averages out this noise while the exchange stays on, allowing faster gates, and additionally suppresses local quasistatic exchange noise, which a simple echo does not mitigate.

Our infidelity does not include coherent errors from the noiseless Hamiltonian, such as the transverse part of the Heisenberg exchange, which is neglected in the Ising limit and causes SWAP-like errors in CZ gates~\cite{meunierEfficientControlledphaseGate2011}. These can be mitigated by large Zeeman-energy differences and by pulse shaping the exchange~\cite{burkardPhysicalOptimizationQuantum1999,RimbachRuss2023,polatPulseShapingUltrafast2026}. Since our protection is intrinsic to the motion, these strategies are in principle compatible with our protocol, provided the noiseless Zeeman energies and exchange remain controlled during shuttling.

Finally, we note that shuttling cannot average out noise that is uniform along the path. An example would be a single barrier gate separating the two shuttling lanes across the entire double-conveyor lanes as proposed in Appendix~\ref{app:individual_control}. Quasistatic fluctuations of its voltage raise or lower the barrier along the entire trajectory and thus globally decrease or increase the exchange. Our protocol does not protect against this error channel.

\section{Effects of Static Charge Disorder}
\label{sec:static_disorder}
We now reintroduce the static charge disorder $\delta V_{\rm dev}^{(\mu)}$ of Eq.~\eqref{eq:full_disorder}. Unlike the charge noise, it is the same in every shot and therefore does not average out, $\langle\delta V_{\rm dev}^{(\mu)}\rangle=\delta V_{\rm dev}^{(\mu)}$, although its spatial average along a sufficiently long path tends to zero, since any nonzero large-area average can be absorbed into the overall energy offset. It also differs between devices, which we track with the superscript $\mu$. The charge noise, in contrast, has zero mean, $\langle\delta V_N(\rv,t;\mu)\rangle=0$, and we assume its statistics to be the same in all devices. The large variance of the charge disorder in realistic devices~\cite{samadiStatisticalStructureCharge2026b} can go beyond what a linear-response theory can properly capture, given the exponential dependence of $J$ on many parameters~\cite{keithImpactChargeNoise2022,shehataModelingSemiconductorSpin2023,willmesExchangeInteractionGatedefined2025}.
\subsection{Phenomenological Ansatz}
For the reasons discussed above, we phenomenologically model the response of the exchange interaction to $\delta V(\rv,t;\mu)$ as
\begin{equation}
    \begin{aligned}
    J^{(\mu)}(\Rv,t)&=J_0\,e^{\gamma^{(\mu)}(\Rv)+\eta(\Rv,t;\mu)}\\
    &\approx J_0\,e^{\gamma^{(\mu)}(\Rv)}\left[1+\eta(\Rv,t;\mu)\right].
    \end{aligned}
    \label{eq:J_gamma_eta}
\end{equation}
The dimensionless fields $\gamma^{(\mu)}(\Rv)$ and $\eta(\Rv,t;\mu)$ describe the response to $\delta V_{\rm dev}^{(\mu)}$ and $\delta V_N$, respectively. Only $\eta$ is stochastic, fluctuating from shot to shot with $\langle\eta\rangle=0$. By contrast, $\gamma^{(\mu)}$ is fixed for a given device and sets the exchange profile $J_0e^{\gamma^{(\mu)}(\Rv)}$. This profile can be mapped out and calibrated away, e.g., by dynamically adjusting the barrier voltages along the path. Without static disorder, or after its effect is calibrated out, $\gamma^{(\mu)}=0$, and Eq.~\eqref{eq:J_gamma_eta} reduces to Eq.~\eqref{eq:J_HeitlerLondon} with $\eta=\delta J/J_0$. The exponential form keeps $J$ positive even for large static shifts, while the linearization in $\eta$ requires sufficiently weak noise for the linear-response theory of Sec.~\ref{sec:Linear_response_theory} to apply. In this section, we treat $\eta$ as quasistatic, $\eta(\Rv,t;\mu)\to\eta(\Rv;\mu)$.

For both fields, we use the normalized exchange correlation $c_{J,\alpha}(\Delta):=C_J(\Delta\,\ahat,0)/C_J(\boldsymbol 0,0)$ for lags $\Delta$ along $\ahat\in\{\xhat,\yhat\}$ [Fig.~\ref{fig:3Exchange_Correlations}(c)]. It is symmetric in $\Delta$ since $C_J$ in Eq.~\eqref{eq:C_J} is even in its spatial argument. The correlations of $\eta$ are set by the kernel $W$, which strictly should be evaluated for the confinement deformed by $\delta V_{\rm dev}^{(\mu)}$. For the device-to-device variations of the interdot distance and confinement widths caused by charge disorder reported in Ref.~\cite{samadiStatisticalStructureCharge2026b}, we find that the normalized exchange correlator remains essentially unchanged (Appendix~\ref{app:static_disorder_kernel}). We therefore use the same normalized correlator for all devices and positions,
\begin{equation}
    \begin{aligned}
    C_\eta(\Delta)&:=\langle\eta(\Rv+\Delta\,\ahat;\mu)\,\eta(\Rv;\mu)\rangle\\
    &=\sigma_\eta^2\,c_{J,\alpha}(\Delta)
    \end{aligned}
    \label{eq:C_eta}
\end{equation}
for all devices and positions, where $\langle\cdot\rangle$ denotes the average over shots for a given device. The static field $\gamma^{(\mu)}$, by contrast, has statistics only over an ensemble of $M$ devices, with device average $\langle f_\mu\rangle_{\rm dev}=\frac1M\sum_{\mu=1}^Mf_\mu$ and $\langle\gamma^{(\mu)}(\Rv)\rangle_{\rm dev}=0$. Since the static disorder can be large, its correlations may differ from the linear response results. We nevertheless expect anticorrelations for longitudinal shuttling, because a disorder feature passes a dot, the barrier and the other dot sequentially, changing the exchange interaction with opposite sign. We therefore assume that $\gamma^{(\mu)}$ has the same correlation function as the exchange interaction fluctuations in the disorder-free case [Eq.~\eqref{eq:C_J} normalized by $C_J(\boldsymbol 0,0)$],
\begin{equation}
    \begin{aligned}
    C_\gamma(\Delta)&:=\langle\gamma^{(\mu)}(\Rv+\Delta\,\ahat)\,\gamma^{(\mu)}(\Rv)\rangle_{\rm dev}\\
    &=\sigma_\gamma^2\,c_{J,\alpha}(\Delta),
    \end{aligned}
    \label{eq:C_gamma}
\end{equation}
with device-independent $\sigma_\gamma$ and $\sigma_\eta$. We do not expect the precise correlation shape of $\gamma^{(\mu)}$ to change our results qualitatively, because motional narrowing is primarily limited by isolated sharp peaks in the exchange interaction along the path. For electron spins in silicon, fluctuations of $\gamma^{(\mu)}$ can also arise from variations of the valley phase along the path~\cite{losertPracticalStrategiesEnhancing2023,volmerMappingValleySplitting2024,volmerMappingGfactorsComplex2026}, since the exchange interaction depends on the valley phase difference between the two dots~\cite{tariqImpactValleyOrbit2022}. A valley-phase difference, however, typically suppresses the exchange interaction~\cite{burkardDispersiveReadoutValley2016}. We therefore expect valley-phase variability to limit motional narrowing less strongly than isolated exchange peaks caused by charge disorder, where much of the noise is accumulated.

For a given device $\mu$, we calibrate the shuttled two-qubit gate to a target phase $\Phi_{\rm target}$ by adjusting the total accumulation time $T_{\rm sh}^{(\mu)}$ at fixed velocity $v$ along direction $\alpha$. Defining $\gamma_\alpha^{(\mu)}(t)\equiv\gamma^{(\mu)}(vt\ahat)$, $T_{\rm sh}^{(\mu)}$ is given by
\begin{align}
    \Phi_{\rm target}=\frac{1}{\hbar}\int_0^{T_{\rm sh}^{(\mu)}}dt\,J_0\,e^{\gamma_\alpha^{(\mu)}(t)}.
    \label{eq:calib_sh}
\end{align}
The phase error of the shuttled gate then arises solely from $\eta$, accumulated along the path and weighted by the local exchange interaction $J_0e^{\gamma_\alpha^{(\mu)}(t)}$. The stationary double dot at $\Rv=\boldsymbol 0$ is calibrated analogously using $J_0e^{\gamma^{(\mu)}(\boldsymbol 0)}$, giving the phase variance $\Phi_{\rm target}^2\sigma_\eta^2$ for every device. Using Eq.~\eqref{eq:C_eta}, the ratio in Eq.~\eqref{eq:ratio_def}, for a given device, is simplified to
\begin{widetext}
\begin{align}
    \mathcal R_\alpha^{(\mu)}=\frac{\left\langle\big(\delta\Phi_{{\rm sh},\alpha}^{(\mu)}\big)^2\right\rangle}{\left\langle\big(\delta\Phi_{\rm st}^{(\mu)}\big)^2\right\rangle}=\int_0^{T_{\rm sh}^{(\mu)}}\!dt\int_0^{T_{\rm sh}^{(\mu)}}\!dt'\,w_\alpha^{(\mu)}(t)\,w_\alpha^{(\mu)}(t')\,c_{J,\alpha}\big(v(t-t')\big),\qquad w_\alpha^{(\mu)}(t)=\frac{e^{\gamma_\alpha^{(\mu)}(t)}}{\int_0^{T_{\rm sh}^{(\mu)}}ds\,e^{\gamma_\alpha^{(\mu)}(s)}},
    \label{eq:ratio}
\end{align}
\end{widetext}
which quantifies the suppression of the infidelity by motional narrowing and intrinsic refocusing. The ratio averages the normalized correlator $c_{J,\alpha}$ over pairs of times, weighted by the normalized local exchange $w_\alpha^{(\mu)}(t)$ along the path. In the disorder-free limit, $\gamma=0$, the weight is uniform and $T_{\rm sh}^{(\mu)}=T_{\rm st}^{(\mu)}=\hbar\Phi_{\rm target}/J_0$. Eq.~\eqref{eq:ratio} then reduces to the device-independent results of Sec.~\ref{sec:phase_continuous}, and at long shuttling distances to Eq.~\eqref{eq:narrowing_ratio} with $\theta=0$ ($\theta=\pi/2$) for $\alpha=x$ ($\alpha=y$). For $\sigma_\gamma>0$, the weight $e^{\gamma_\alpha^{(\mu)}(t)}$ concentrates where exchange peaks. Since the exchange fluctuations are (approximately) proportional to the exchange interaction itself, most of the phase error is accumulated at these peaks.

\subsection{Infidelity Suppression}\label{sec:disorder_results}
\begin{figure}
    \centering
    \includegraphics[width=1\linewidth]{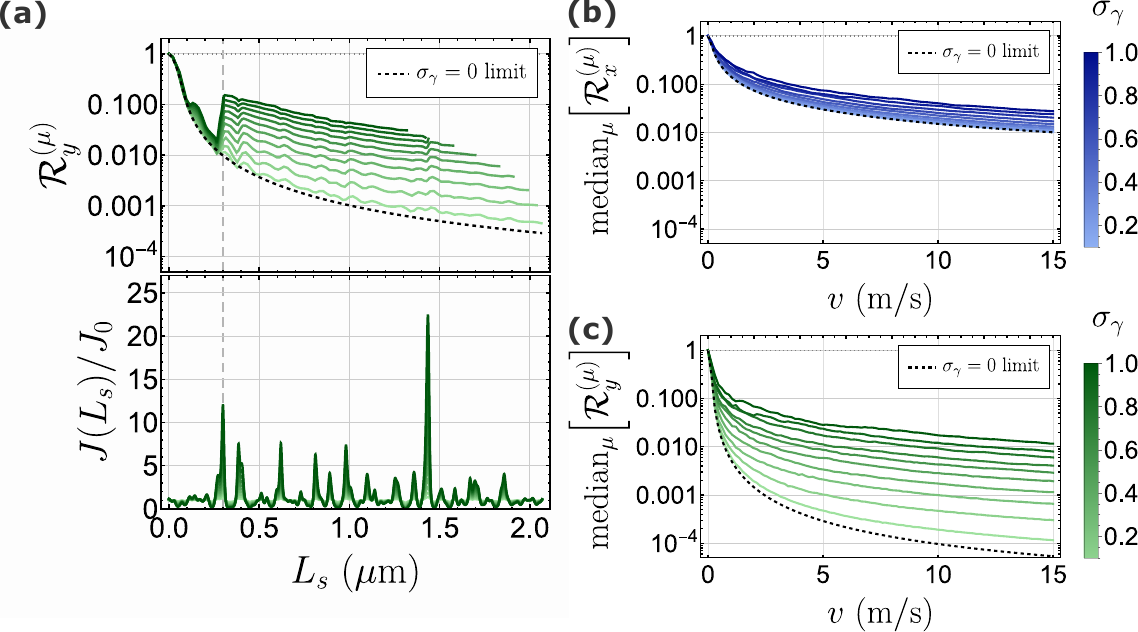}
    \caption{Motional narrowing with static charge disorder [Eq.~\eqref{eq:J_gamma_eta}] for quasistatic OU disorder with $\lambda_c=30$~nm. Panel (a) shows the phase variance suppression factor $\mathcal R_y^{(\mu)}$ of Eq.~\eqref{eq:ratio} for a single device ($\mu=1$) and longitudinal shuttling versus the shuttled distance $L_s=vT_{\rm sh}^{(\mu)}$, with $v$ swept from 0 to $5$~nm/ns (top), and the corresponding exchange landscape $J/J_0=e^{\gamma^{(\mu)}}$ along $y$ (bottom), for ten equally spaced values $\sigma_\gamma=0.1,0.2,\dots,1$ (light to dark). All curves use the same realization of $\gamma^{(\mu)}$, rescaled with $\sigma_\gamma$, and end at shorter $L_s$ for larger $\sigma_\gamma$, since the calibrated gate time $T_{\rm sh}^{(\mu)}$ [Eq.~\eqref{eq:calib_sh}] decreases. Panel (b) [(c)] shows the median of $\mathcal R_x^{(\mu)}$ [$\mathcal R_y^{(\mu)}$] over $\mu=1,\dots,100$ device realizations versus $v$ swept from 0 to $5$~nm/ns. Black dashed lines show the disorder-free limit $\sigma_\gamma=0$.}
    \label{fig:5Static_Charge_Disorder}
\end{figure}

Fig.~\ref{fig:5Static_Charge_Disorder} illustrates the effect of static charge disorder. Fig.~\ref{fig:5Static_Charge_Disorder}(a) shows $\mathcal R_y^{(\mu)}$ for longitudinal shuttling in a single device as a function of the equivalent shuttled distance $L_s=vT_{\rm sh}^{(\mu)}$, with $v$ from 0 to $5\,\rm nm/ns$. Because exchange depends exponentially on $\gamma^{(\mu)}$, a large $\sigma_\gamma$ also increases the average noiseless exchange interaction $J_0e^{\gamma^{(\mu)}}$. The calibrated gate time $T_{\rm sh}^{(\mu)}$ therefore tends to decrease with $\sigma_\gamma$, as does the maximum distance reached. We plot the results against $L_s$ to show where along the path motional narrowing becomes less effective. The ratio remains close to the disorder-free limit until the double dot reaches the first pronounced peak of the exchange landscape, where it rises sharply. In this example, this occurs at $L_s\approx0.3\,\rm\mu m$, coinciding with the first pronounced peak of $J(y)$ in the lower graph of Fig.~\ref{fig:5Static_Charge_Disorder}(a). Since the noise scales with the local exchange, most of the phase error is accumulated near such peaks, as reflected by the weight $w_\alpha^{(\mu)}$ in Eq.~\eqref{eq:ratio}. A single peak within the covered distance therefore strongly limits motional narrowing and intrinsic refocusing. Once the trajectory crosses several exchange peaks, motional narrowing becomes effective again as the noise is averaged across them, although it remains weaker than for a uniform exchange along the full path.

Figs.~\ref{fig:5Static_Charge_Disorder}(b) and (c) show the median of $\mathcal R_\alpha^{(\mu)}$ over device realizations. For transversal shuttling, the median remains within a factor of about three of the disorder-free limit. Longitudinal shuttling is more sensitive to increasing $\sigma_\gamma$, degrading by more than two orders of magnitude at $\sigma_\gamma=1$, yet still outperforming transversal shuttling. At this disorder strength, the exchange landscape already develops peaks exceeding the background exchange by a factor of ten or more over the distances considered here. The strong longitudinal suppression relies on intrinsic refocusing as a local perturbation passes the two dots and the barrier, producing compensating over- and under-rotations. This mechanism requires comparable frozen-in exchange, and consequently comparable noise amplitudes, at these positions. A nonuniform exchange landscape weights the contributions unequally and degrades the refocusing. The comparison is somewhat conservative, since increasing $\sigma_\gamma$ also raises the average exchange and thereby shortens the gate time. In experiments, the exchange can be reduced globally, for example through the voltage applied at the barrier gate between the shuttling lanes [Fig.~\ref{fig:App_Diagonal_Shuttling}(a)], restoring a comparable gate time while reducing the relative accumulated exchange-phase variance.
Since $\gamma^{(\mu)}$ is static, it can be mapped out for each device. Static disorder can then be mitigated by dynamically suppressing the exchange where it rises substantially above its average. We find that motional narrowing remains effective as long as exchange variations along the path are moderate, so calibration need only flatten pronounced peaks rather than the entire exchange landscape.

Our analysis assumes that the double dot remains in the symmetric setup along the entire path, where the exchange is insensitive to detuning fluctuations to linear order. Large static charge disorder can, however, shift the potentials relative to each other and induce a sizable position-dependent detuning~\cite{samadiStatisticalStructureCharge2026b}. Away from the symmetric setup, the exchange becomes linearly sensitive to detuning noise, introducing an additional error channel not captured by the kernels of Sec.~\ref{sec:Linear_response_theory}. Such detuning may also modify the correlators $C_\gamma$ and $C_\eta$ and thereby the spatial averaging discussed above. Keeping the double dot close to the symmetric setup, e.g., by compensating the static detuning through independent control of the two shuttling lanes (see Appendix~\ref{app:individual_control}), is therefore beneficial for suppressing detuning noise~\cite{martinsNoiseSuppressionUsing2016,reedReducedSensitivityCharge2016}. Since this effect is not included in our analysis, imperfect conveyor calibration may further limit motional narrowing in experiment.

\section{Sparse Qubit Array Implementation}
\label{sec:sparse_array}
We next consider an implementation in a sparse qubit array using the hop-and-hold protocol [Figs.~\ref{fig:schematic}(e) and~\ref{fig:schematic}(f)]. Rather than moving continuously, the double dot hops between array sites, holding at each site with the exchange switched on to accumulate part of the target phase, while the exchange is turned off during the hops. The exchange noise is therefore sampled at a discrete sequence of sites, and the phases accumulated during the individual holds add to the total gate phase. Much of the preceding analysis carries over in discretized form, but discrete sampling introduces qualitative differences that we focus on below.

\subsection{Protection against Single Perturbations}\label{sec:hop_protection}
The double dot holds at $N$ stops $\Rv_n=(n-1)d\,\ahat$ ($n=1,\dots,N$), hopping transversally, perpendicular to the interdot axis, for $\alpha=x$ [Fig.~\ref{fig:schematic}(f)], or longitudinally, along it, for $\alpha=y$ [Fig.~\ref{fig:schematic}(e)]. At each stop the exchange is switched on for the same dwell time $\tau$. Between holds, it is switched off for a downtime $t_{{\rm off},\alpha}$ that includes the hop to the next stop, during which the exchange can be suppressed, for example by raising the barrier, as well as, specific to controlled-phase gates, the finite exchange ramps required to avoid SWAP errors~\cite{xueQuantumLogicSpin2022a,RimbachRuss2023}. For longitudinal hops, the downtime can be up to twice as long because the leading dot may need to be emptied first, so that the spins move sequentially. Hold $n$ thus starts at $t_n=(n-1)t_{{\rm s},\alpha}$, with period $t_{{\rm s},\alpha}=\tau+t_{{\rm off},\alpha}$, and the total gate time is
\begin{align}
    T_{\rm sh}(N)=N\tau+(N-1)t_{{\rm off},\alpha},
    \label{eq:hop_total_time}
\end{align}
whereas a stationary double dot with the same exchange accumulates the same phase within the exchange-on time $T_{\rm st}=N\tau$.
Analogous to Eq.~\eqref{eq:dPhi_theta}, the random phase contribution accumulated during hold $n$ is
\begin{align}
    \delta\Phi_n=\frac{1}{\hbar}\int_{t_n}^{t_n+\tau}dt\,\delta J(\Rv_n,t),
    \label{eq:hop_phase_single_stop}
\end{align}
with $\delta J(\Rv_n,t)$ from Eq.~\eqref{eq:delta_J_HeitlerLondon}, so each stop samples $\delta V$ through the same kernel $W$, shifted by $\Rv_n$. The total random phase contribution is
\begin{align}
    \delta\Phi_{{\rm sh},\alpha}(N)=\sum_{n=1}^N\delta\Phi_n.
    \label{eq:hop_phase}
\end{align}

As in Sec.~\ref{sec:smooth_protection}, we first consider a single local perturbation [Eq.~\eqref{eq:single_perturbation}] in the quasistatic limit, $\beta(t)=1$. Each hold then contributes $\delta\Phi_n=A\tau W(\rv_N-\Rv_n)/\hbar$. Assuming again that the double dot fully passes the perturbation, so that the first and last stops lie far from $\rv_N$, we extend the sum in Eq.~\eqref{eq:hop_phase} to $n\in\mathbb Z$,
\begin{align}
    \delta\Phi_{{\rm sh},\alpha}=\frac{A\tau}{\hbar}\sum_{n\in\mathbb Z}W(\rv_N+nd\,\ahat).
    \label{eq:hop_lattice_sum}
\end{align}
Therefore, the line integrals of the continuous protocol [Eq.~\eqref{eq:accumulated_phase_single_perturbation_quasistatic_x}] are replaced by a discrete sum over the stop positions.

This lattice sum vanishes exactly only for $W_d$, and only for longitudinal hops. Since the two spins in the array are separated by one site spacing $d$, the site occupied by the leading spin during one hold is occupied by the lagging spin during the next. A local perturbation displaces the electron at that site in the same way both times, but increases the interdot distance in one hold and decreases it in the other. The corresponding $W_d$ contributions to Eq.~\eqref{eq:hop_lattice_sum} therefore cancel pairwise. No such sign reversal occurs for transversal hops, so $W_d$ remains finite. The sums of the remaining kernels are generally nonzero in both directions. This differs from continuous longitudinal shuttling, where the line integrals of $W_B$ and $W_{\ell y}$ vanish as well. Sampling these kernels only at stops separated by $d$ does not reproduce those line integrals, so both $W_B$ and $W_{\ell y}$ contribute for longitudinal hops too.

With finite temporal correlations, the perturbation may change between successive holds. As in continuous shuttling, the intrinsic refocusing of $W_d$ remains effective for slowly time-varying fluctuations that are nearly constant over the few holds required to pass them, but breaks down for faster fluctuations.

\subsection{Infidelity Suppression via Motional Narrowing Effects}
\label{sec:hop_gates}
\begin{figure}
    \centering
    \includegraphics[width=1\linewidth]{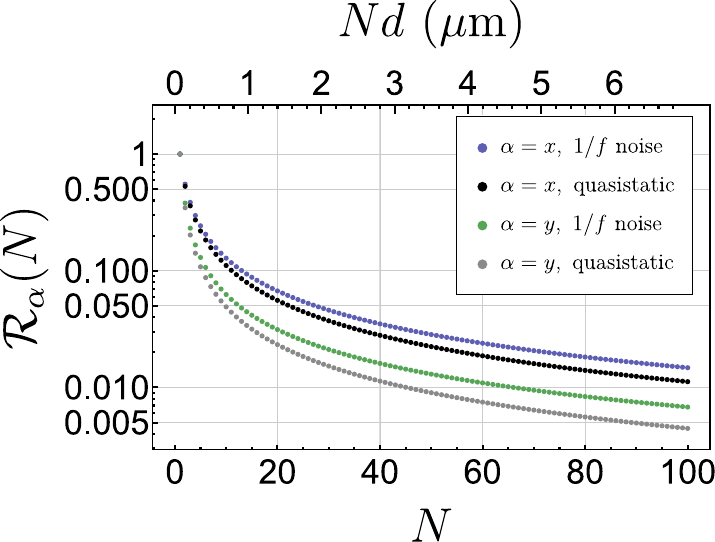}
    \caption{Phase variance suppression factor $\mathcal R_\alpha(N)$ of Eq.~\eqref{eq:hop_ratio} for the hop-and-hold protocol [Figs.~\ref{fig:schematic}(e) and~\ref{fig:schematic}(f)] versus the number of stops $N$ for transversal ($\alpha=x$) and longitudinal ($\alpha=y$) hops, for OU disorder with $\lambda_c=30$~nm, at fixed total exchange-on time $T_{\rm st}=N\tau=\pi\hbar/J_0\approx414$~ns. Shown are $1/f$ noise with $\omega_{\rm uv}=2\pi\times10$~GHz, $\omega_{\rm ir}=2\pi/(1\,{\rm s})$ and downtime $t_{\rm off}/T_{\rm st}=1\%$ (blue, green), and the quasistatic result of Eq.~\eqref{eq:hop_ratio_qs} (black, gray). The top axis gives the traversed distance $Nd$.}
    \label{fig:6Hop_and_Hold}
\end{figure}
We now consider the extended disorder fields of Sec.~\ref{sec:disorder_fields}, sampled at the stops defined in Sec.~\ref{sec:hop_protection}, including temporal correlations. Substituting the exchange correlator of Eq.~\eqref{eq:C_J} into the variance of Eq.~\eqref{eq:hop_phase} gives
\begin{equation}
    \begin{aligned}
    \langle\delta\Phi_{{\rm sh},\alpha}(N)^2\rangle={}&\frac{1}{\hbar^2}\sum_{n,m=1}^N\int_{t_n}^{t_n+\tau}\!dt\int_{t_m}^{t_m+\tau}\!dt'\\
    &\times C_J(\Rv_n-\Rv_m,t-t')\\
    ={}&\frac{\tau^2}{\hbar^2}\int\frac{d^2k}{(2\pi)^2}S_V(k)|\tilde W(\kv)|^2F_N(\kv),
    \end{aligned}
    \label{eq:hop_phase_variance}
\end{equation}
the discrete analogue of Eq.~\eqref{eq:phase_variance_theta}, with
\begin{equation}
    \begin{aligned}
    F_N(\kv)={}&\int\frac{d\omega}{2\pi}s^{\rm t}(\omega)\operatorname{sinc}^2\left(\frac{\omega\tau}{2}\right)\\
    &\times\frac{\sin^2[N(\omega t_{{\rm s},\alpha}-k_\alpha d)/2]}{\sin^2[(\omega t_{{\rm s},\alpha}-k_\alpha d)/2]}.
    \end{aligned}
    \label{eq:hop_filter}
\end{equation}
The function $F_N$ takes the role of $F_T$ in Eq.~\eqref{eq:filter_function}. The downtime thus enters only through the period $t_{{\rm s},\alpha}$.

As reference, we use a stationary double dot that accumulates the same target phase at the same $J_0$, and hence with the same total exchange-on time $T_{\rm st}=N\tau$. Its phase variance is given by Eq.~\eqref{eq:phase_variance_theta} at $v=0$ and $T=T_{\rm st}$. The ratio of Eq.~\eqref{eq:ratio_def} then becomes
\begin{align}
    \mathcal R_\alpha(N)=\frac{\langle\delta\Phi_{{\rm sh},\alpha}(N)^2\rangle}{\langle\delta\Phi_{\rm st}^2\rangle}.
    \label{eq:hop_ratio}
\end{align}
Unlike continuous conveyor shuttling, where the traversed distance is set by the velocity, the improvement here is controlled by the number of stops $N$. The target phase fixes the total exchange-on time $T_{\rm st}=N\tau$, so increasing $N$ shortens each hold while sampling more sites. For $1/f$ noise, $\mathcal R_\alpha(N)$ also depends on the downtime through $t_{{\rm s},\alpha}$, because the noise sources can evolve while the exchange interaction is off.

Fig.~\ref{fig:6Hop_and_Hold} shows $\mathcal R_\alpha(N)$ for OU disorder with $\lambda_c=30$~nm. In the quasistatic limit, $s^{\rm t}(\omega)=2\pi\delta(\omega)$, the downtime drops out of the phase variance and only increases the total gate time. We can then proceed as for the exchange-conveyor shuttle. Using the stationary phase variance $\sigma_J^2T_{\rm st}^2/\hbar^2$ and the normalized exchange correlation $c_{J,\alpha}$ of Sec.~\ref{sec:static_disorder}, the ratio of the shuttled to stationary phase variances becomes
\begin{equation}
    \begin{aligned}
    \mathcal R_\alpha(N)&=\frac{1}{N^2}\sum_{n,m=1}^Nc_{J,\alpha}\big((n-m)d\big)\\
    &\overset{N\to\infty}{\approx}\frac{1}{N}\sum_{m\in\mathbb Z}c_{J,\alpha}(md).
    \end{aligned}
    \label{eq:hop_ratio_qs}
\end{equation}
The discrete sum over exchange correlations at lags $md$ thus plays the role of the narrowing length, $\lambda_{\rm nar}\to d\sum_m c_{J,\alpha}(md)$, so that $\mathcal R_\alpha(N)$ again decays inversely with the traversed distance $Nd$, as in Eq.~\eqref{eq:narrowing_ratio}. The sum is dominated by the nearest neighbors, $m=\pm1$, because for $|m|\geq2$ the lag exceeds the range of the exchange correlation and $c_{J,\alpha}(md)$ is negligible [see also the vertical line at $\Delta=d$ in Fig.~\ref{fig:3Exchange_Correlations}(c)]. Hence, for large $N$, $\mathcal R_\alpha(N)\approx[1+2c_{J,\alpha}(d)]/N$. For transversal hops, $c_{J,x}(d)>0$, so neighboring stops add constructively. For longitudinal hops, the exchange is anticorrelated between neighboring stops, $c_{J,y}(d)<0$, so their contributions partially cancel and motional narrowing is more effective. Numerically, we find $\lambda_{\rm nar}\approx1.12\,d\approx78$~nm for transversal and $\lambda_{\rm nar}\approx0.45\,d\approx31$~nm for longitudinal hops (Table~\ref{tab:summary}). For transversal hops, $\mathcal R_x$ falls to about $10^{-2}$ at $Nd\approx7~\mu$m, matching the suppression of continuous transversal shuttling over the same distance [Fig.~\ref{fig:4Motional_Narrowing_In_Exchange}(a)]. Longitudinal hops remain superior, reaching $\mathcal R_y\approx5\times10^{-3}$, but lose most of the pronounced advantage of continuous longitudinal shuttling. The reason is that discrete hopping samples the longitudinal anticorrelation [Fig.~\ref{fig:3Exchange_Correlations}(c)] only at lags $md$ rather than integrating over it continuously. Equivalently, only $W_d$ refocuses exactly, while $W_B$ and $W_{\ell y}$ remain finite (Sec.~\ref{sec:hop_protection}).

With $1/f$ noise and a downtime of $t_{\rm off}/T_{\rm st}=1\%$, both ratios increase moderately. Suppressing the phase variance by one (two) orders of magnitude then requires $N=13$ ($150$) transversal and $N=7$ ($66$) longitudinal hops (Table~\ref{tab:summary}). For simplicity, we use the same downtime in both directions, although it may be longer for longitudinal hops as discussed in Sec.~\ref{sec:hop_protection}. The resulting gate-time overhead grows linearly with $N$, $T_{\rm sh}(N)/T_{\rm st}=1+(N-1)t_{\rm off}/T_{\rm st}$, and reaches about $2.5$ for $N=150$.

\subsubsection{Experimental Realization}\label{sec:hop_experiment}
For $T_{\rm st}\approx414$~ns, a downtime of $1\%$ corresponds to about $4$~ns. Spin-coherent hops as short as $1$~ns have been demonstrated experimentally~\cite{mortemousqueEnhancedSpinCoherence2021,wangOperatingSemiconductorQuantum2024,unseldBasebandControlSingleelectron2025,ivlevSparseQubitOperation2026a}, indicating that downtimes well below the two-qubit gate time are achievable. We therefore expect the resulting gate-time overhead to remain moderate.

For hole spins in germanium, charge disorder and strain can produce site-to-site variations of the $g$-tensor, so that fast hops rotate the spins, as exploited in hopping gates~\cite{wangOperatingSemiconductorQuantum2024}. Unless accounted for, these rotations between holds introduce coherent errors in two-qubit gates. The resulting gate remains deterministic and protected against charge noise, but must be calibrated because the rotations are not known a priori. Adiabatic hopping with respect to the local Zeeman-field tilt suppresses these rotations, but can require substantially slower hops than orbital adiabaticity alone. Reducing dot-to-dot $g$-tensor variability is therefore advantageous for hole-spin platforms, e.g., by operating the hole spin qubits in unstrained germanium quantum wells~\cite{mauroHoleSpinQubits2025a,costaBuriedUnstrainedGermanium2026,valvoElectricallyTuneableVariability2025}, by growing the heterostructure on germanium rather than silicon wafers~\cite{stehouwerGermaniumWafersStrained2023,johnRobustLocalisedControl2025}, or by operating with an out-of-plane magnetic field.

The hop-and-hold protocol is particularly well suited to sparse qubit arrays~\cite{ivlevOperatingSemiconductorQubits2025,ivlevSparseQubitOperation2026a}. A merged barrier can substantially reduce control-line requirements, at the cost of sparse array occupancy~\cite{ivlevOperatingSemiconductorQubits2025}. The empty dots required for individual spin control then become a built-in resource for implementing the shuttled two-qubit gate. Such architectures are also naturally calibrated across many site pairs. This calibration can absorb much of the static exchange variation discussed in Sec.~\ref{sec:static_disorder}, bringing the exchange amplitudes at different holds closer together and preserving the effectiveness of motional narrowing and intrinsic refocusing.

\section{Conclusion and Outlook}
\label{sec:conclusion}
We have shown that shuttling an exchange-coupled double quantum dot can intrinsically suppress charge-noise-induced errors during two-qubit gates. The underlying protection arises from the interplay between motional narrowing and the spatial structure of the exchange response. While motion averages fluctuations from different noise sources, it can also refocus the contribution of an individual source. In particular, a local electrostatic perturbation affects the exchange with opposite signs near the dots and the interdot barrier. During longitudinal shuttling, the resulting over- and under-rotations largely compensate, enabling intrinsic refocusing without reversing the exchange interaction or interrupting the gate.

For the exchange-conveyor protocol, transversal shuttling suppresses the exchange phase variance by one order of magnitude after a shuttled distance shorter than $1\,\mu{\rm m}$ in the presence of $1/f$ noise, with a second order of magnitude reached at about 10-fold distance (Table~\ref{tab:summary}). Longitudinal shuttling is markedly more effective, reaching one order of magnitude of suppression after about $100\,{\rm nm}$ and two orders after less than $1\,\mu{\rm m}$, owing to the intrinsic refocusing of individual perturbations on top of spatial averaging.

Static charge disorder weakens this protection by introducing spatial variations in the exchange coupling. Pronounced exchange peaks concentrate phase accumulation within short segments of the trajectory and disrupt the cancellation of local perturbations. Nevertheless, substantial suppression survives even for strongly nonuniform exchange profiles. Our results suggest that selectively compensating pronounced exchange peaks, while maintaining the double dot near its symmetric operating point, may substantially reduce the calibration requirements for experimental implementations.

In sparse qubit arrays, the vacant sites required for individual spin control with a merged barrier~\cite{ivlevOperatingSemiconductorQubits2025,ivlevSparseQubitOperation2026a} provide a natural resource for implementing the hop-and-hold protocol. By distributing the accumulation of the exchange phase over successive stops, we find that a tenfold reduction in phase variance requires only $7$ longitudinal or $13$ transversal stops, while a hundredfold reduction requires $66$ or $150$ stops, respectively. The associated gate-time overhead is set by the time spent hopping between sites. Moreover, calibrating the exchange interaction for each pair of sites can largely compensate for static disorder by ensuring uniform phase accumulation across successive stops.

Although our analysis focused on charge noise in the exchange interaction, motional narrowing of single-qubit noise remains active while the exchange is on. Shuttling can therefore suppress local errors from both charge noise and magnetic fluctuations without interrupting the interaction for echo pulses, allowing the two-qubit gate to proceed continuously. Importantly, shuttling circumvents the minimal number of exchange and single-qubit pulses that a stationary double dot otherwise requires for a two-qubit gate robust against errors in the exchange~\cite{ichikawaMinimalRobustComposite2013}.

Our results may also apply to exchange-based multi-spin encodings, such as exchange-only qubits~\cite{Burkard2023-ex}. These can be shuttled with the exchange off~\cite{zhangTrajectoryDependentDecoherenceLeakage2026}, which avoids exchange noise but leaves the computational states unprotected against leakage. Keeping the exchange on separates the computational and leakage subspaces at the cost of additional exchange noise. Our results suggest that this noise can itself be reduced by motional narrowing, making shuttling with finite exchange a potentially useful operating regime.

More broadly, our analysis shows that qubit transport and entangling operations can be designed jointly. In architectures that already rely on spin shuttling for connectivity~\cite{langrockBlueprintScalableSpin2023,caiLoopedPipelinesEnabling2023,siegelEarlyFaultTolerance2024,Knne2024,siegelQuantumSnakesPlane2026,chadwickCAbLECAREfficientlyScheduling2026}, qubits could accumulate the desired entangling phase in transit while their motion intrinsically suppresses errors.

\section*{Data availability}
Simulation software and data analysis scripts supporting this work are available at \doi{10.5281/zenodo.25290940}.
\begin{acknowledgments}
We thank Y. Matsumoto, A.S. Ivlev and all members of the Vandersypen, Veldhorst, Bosco, and Rimbach-Russ groups for valuable discussions and feedback.

This research was supported by the Horizon Europe programme of the European Union under grant agreement number 101174557 (QLSI2), by the Army Research Office under Award Number: W911NF-23-1-0110, and by NCCR Spin (grant number 225153). M.R.-R. additionally acknowledges support from the Dutch Research Council (NWO) under Award Number Vidi TTW 22204. The views and conclusions contained in this document are those of the authors and should not be interpreted as representing the official policies, either expressed or implied, of the Army Research Office or the U.S. Government. The U.S. Government is authorized to reproduce and distribute reprints for Government purposes notwithstanding any copyright notation herein.

During the preparation of this work, the authors used generative artificial intelligence tools. In particular, AI (Claude Opus 5.5 and Fable 5.1) was used to assist with numerical code and with writing and editing the manuscript, in accordance with the authors' instructions. All AI-generated outputs were independently verified and reviewed by the authors. The authors retained full responsibility for the scientific content, interpretations, and conclusions of this work.

\end{acknowledgments}

\onecolumngrid
\appendix

\section{Derivation of the Linear Response Theory}
\label{app:linresp}
We here derive the linear-response kernels introduced in Sec.~\ref{sec:Linear_response_theory}. Near dot $i$'s center, $V_{\rm conf}(\rv)$ is parabolic and axis-aligned, $V_{\rm conf}(\rv)\approx\frac12 m\omega_{xi}^2(x-X_i)^2+\frac12 m\omega_{yi}^2(y-Y_i)^2$, with confinement frequencies $\omega_{xi},\omega_{yi}$ related to the harmonic oscillator lengths $\ellxi,\ellyi$ via $\hbar\omega_{xi}=\hbar^2/(m\ellxi^2)$ and $\hbar\omega_{yi}=\hbar^2/(m\ellyi^2)$. Treating $\delta V$ as a perturbation, within first-order perturbation theory the single-particle wavefunction of dot $i$ is given by
\begin{align}
\phi_i(\rv)\approx{}&\varphi^{(0,0)}_i(\rv)
  +\sum_{(n_x,n_y)\neq(0,0)}^{}c_{n_x,n_y}^{(i)}(\Rv) \varphi_i^{(n_x,n_y)}(\rv),
  \label{eq:phi_expand_sum}\\
c_{n_x,n_y}^{(i)}(\Rv)={}&
  \frac{\bra{n_x,n_y}\delta V(\rv+\Rv)\ket{0,0}_i}{E_{0,0}-E_{n_x,n_y}}
  =-\frac{1}{\hbar\omega_{xi}n_x+\hbar\omega_{yi}n_y}
    \int d^2r   \varphi_i^{(n_x,n_y)}(\rv)   \delta V(\rv+\Rv)   \varphi_i^{(0,0)}(\rv).
  \label{eq:c_coeff}
\end{align}
Here, $\varphi_i^{(n_x,n_y)}(\rv)$ are the harmonic-oscillator eigenstates of $h(\rv)$ localized on dot $i$, labelled by the non-negative integers $(n_x,n_y)$ and with energy $E_{n_x,n_y}-E_{0,0}=\hbar\omega_{xi}n_x+\hbar\omega_{yi}n_y$ relative to the ground state $\varphi_i^{(0,0)}(\rv)$, the clean orbital of dot $i$ in the absence of disorder. Importantly, Eq.~\eqref{eq:c_coeff} shows that each $c_{n_x,n_y}^{(i)}(\Rv)$ is a linear functional of $\delta V$. While higher excited states also contribute to linear order in $\delta V$, they are typically separated from the ground state by a larger energy difference. To obtain tractable analytic results, we truncate the sum to $n_x+n_y\leq 2$.

Recall from Eq.~\eqref{eq:H_maintext} that $H=H_0+\delta V(\rv_1+\Rv)+\delta V(\rv_2+\Rv)$, with $H_0(\rv_1,\rv_2)=h(\rv_1)+h(\rv_2)+H_C(\rv_1,\rv_2)$ the disorder-free two-particle Hamiltonian. The exchange energy splits exactly as
\begin{equation}
    J=\underbrace{\bra{\Psi_-}H_0\ket{\Psi_-}-\bra{\Psi_+}H_0\ket{\Psi_+}}_{J_{\rm orb}}+\bra{\Psi_-}\delta V(\rv_1+\Rv)+\delta V(\rv_2+\Rv)\ket{\Psi_-}-\bra{\Psi_+}\delta V(\rv_1+\Rv)+\delta V(\rv_2+\Rv)\ket{\Psi_+}.
    \label{eq:J_split_exact}
\end{equation}
Since $\phi_i=\varphi_i^{(0,0)}+O(\delta V)$ [Eq.~\eqref{eq:phi_expand_sum}], $\Psi_\pm$ reduces at zeroth order to $\Psi_\pm^0(\rv_1,\rv_2)=[\varphi_1^{(0,0)}(\rv_1)\varphi_2^{(0,0)}(\rv_2)\pm\varphi_1^{(0,0)}(\rv_2)\varphi_2^{(0,0)}(\rv_1)]/\sqrt{2(1\pm S_0^2)}$, with the overlap of the clean orbitals $S_0=\int d^2r   \varphi_1^{(0,0)}(\rv)\varphi_2^{(0,0)}(\rv)$. Because the second term of Eq.~\eqref{eq:J_split_exact} is already linear in $\delta V$, replacing $\Psi_\pm\to\Psi_\pm^0$ changes it only at $O(\delta V^2)$. We therefore define $\delta J_B$ to be this leading-order piece,
\begin{equation}
    \delta J_B:=\bra{\Psi_-^0}\delta V(\rv_1+\Rv)+\delta V(\rv_2+\Rv)\ket{\Psi_-^0}-\bra{\Psi_+^0}\delta V(\rv_1+\Rv)+\delta V(\rv_2+\Rv)\ket{\Psi_+^0},
    \label{eq:J_linear_split}
\end{equation}
so that $J=J_{\rm orb}+\delta J_B+O(\delta V^2)$. At $\delta V=0$, $\delta J_B$ vanishes and $J_{\rm orb}$ reduces to the clean exchange energy $J_0=\bra{\Psi_-^0}H_0\ket{\Psi_-^0}-\bra{\Psi_+^0}H_0\ket{\Psi_+^0}$. The term $\delta J_B$ captures the explicit action of $\delta V$ on the clean states, while $J_{\rm orb}$ captures how the deformed orbitals $\phi_1,\phi_2$ modify the exchange energy evaluated with the clean Hamiltonian $H_0$.

Expanding $\bra{\Psi_\pm^0}\delta V(\rv_1+\Rv)+\delta V(\rv_2+\Rv)\ket{\Psi_\pm^0}$ in terms of $\varphi_1^{(0,0)},\varphi_2^{(0,0)}$ gives
\begin{equation}
    \bra{\Psi_\pm^0}\delta V(\rv_1+\Rv)+\delta V(\rv_2+\Rv)\ket{\Psi_\pm^0}=\frac{\int d^2r   [\rho_1(\rv)+\rho_2(\rv)] \delta V(\rv+\Rv)\pm2S_0\int d^2r   \rho_{12}(\rv)   \delta V(\rv+\Rv)}{1\pm S_0^2},
    \label{eq:one_body_lemma}
\end{equation}
where $\rho_i(\rv)=[\varphi_i^{(0,0)}(\rv)]^2$ ($i=1,2$) and $\rho_{12}(\rv)=\varphi_1^{(0,0)}(\rv)\varphi_2^{(0,0)}(\rv)$. Combining the integrals yields
\begin{equation}
    \delta J_B=\int d^2r   W_B(\rv)   \delta V(\rv+\Rv),
    \label{eq:WB_def}
\end{equation}
with $W_B$ given in Eq.~\eqref{eq:WB_main} of the main text.

For the contribution of the deformed orbitals we introduce the helper function
\begin{equation}
    \Phi_i(x,y;X_i,Y_i,\ellxi,\ellyi,\gamma_i)=\frac{(1-2\gamma_i^2)^{1/4}}{\sqrt{\pi\ellxi\ellyi}}\exp\left[-\frac{(x-X_i)^2}{2\ellxi^2}-\frac{(y-Y_i)^2}{2\ellyi^2}+\frac{\sqrt2 \gamma_i(x-X_i)(y-Y_i)}{\ellxi\ellyi}\right],
    \label{eq:helper_def}
\end{equation}
where $X_i,Y_i$ are the coordinates of dot $i$'s center and $\gamma_i$ is a dimensionless shear parameter. The relevant excited states can be expressed as derivatives of this function. Importantly, $\Phi_i$ is normalized to unity, $\int d^2r   |\Phi_i(x,y;X_i,Y_i,\ellxi,\ellyi,\gamma_i)|^2=1$, for any choice of the five parameters $(X_i,Y_i,\ellxi,\ellyi,\gamma_i)$ with $|\gamma_i|<1/\sqrt2$. At $\gamma_i=0$, $\Phi_i$ reduces to the clean, axis-aligned orbital already appearing in Eq.~\eqref{eq:phi_expand_sum}, i.e., $\varphi_i^{(0,0)}(\rv)=\Phi_i(x,y;X_i,Y_i,\ellxi,\ellyi,0)$. With this identification one can derive
\begin{subequations}
\begin{align}
    \varphi_i^{(1,0)}(x,y)=&\sqrt 2\ellxi \partial_{Xi}\Phi_i(x,y;X_i,Y_i,\ellxi,\ellyi,\gamma_i)|_{\gamma_i=0}\\
    \varphi_i^{(0,1)}(x,y)=&\sqrt 2\ellyi \partial_{Yi}\Phi_i(x,y;X_i,Y_i,\ellxi,\ellyi,\gamma_i)|_{\gamma_i=0}\\
    \varphi_i^{(2,0)}(x,y)=&\sqrt 2\ellxi \partial_{\ell xi}\Phi_i(x,y;X_i,Y_i,\ellxi,\ellyi,\gamma_i)|_{\gamma_i=0}\\
    \varphi_i^{(0,2)}(x,y)=&\sqrt 2\ellyi \partial_{\ell yi}\Phi_i(x,y;X_i,Y_i,\ellxi,\ellyi,\gamma_i)|_{\gamma_i=0}\\
    \varphi_i^{(1,1)}(x,y)=&\sqrt 2 \partial_{\gamma i}\Phi_i(x,y;X_i,Y_i,\ellxi,\ellyi,\gamma_i)|_{\gamma_i=0}.
\end{align}
\end{subequations}

Each excited-state term in Eq.~\eqref{eq:phi_expand_sum} can thus be rewritten as a derivative of $\Phi_i$. For each channel, we define a disorder-induced displacement, width change, or shear that absorbs both the perturbation coefficient $c_{n_x,n_y}^{(i)}$ and the length scale set by the corresponding identity above,
\begin{subequations}
\begin{align}
    &\Delta X_i=\sqrt 2 \ellxi   c_{1,0}^{(i)}, &\Delta Y_i=\sqrt 2 \ellyi   c_{0,1}^{(i)}\\
    &\Delta \ellxi=\sqrt 2 \ellxi   c_{2,0}^{(i)}, & \Delta \ellyi=\sqrt 2 \ellyi   c_{0,2}^{(i)}\\
    &\Delta \gamma_i=\sqrt 2   c_{1,1}^{(i)}.
\end{align}
\end{subequations}
Since each $c_{n_x,n_y}^{(i)}$ is linear in $\delta V$ [Eq.~\eqref{eq:c_coeff}] and the prefactors above are fixed, $\Delta X_i,\Delta Y_i,\Delta\ellxi,\Delta\ellyi,\Delta\gamma_i$ are themselves linear in $\delta V$. It then follows that the right-hand side of Eq.~\eqref{eq:phi_expand_sum} becomes
\begin{equation}
    \begin{aligned}
    \phi_i(\rv)\approx& (1+\Delta X_i\partial_{Xi}+\Delta Y_i\partial_{Yi}+\Delta \ellxi\partial_{\ell xi}+\Delta \ellyi\partial_{\ell yi}+\Delta \gamma_i\partial_{\gamma i})\Phi_i(x,y;X_i,Y_i,\ellxi,\ellyi,\gamma_i)\Big|_{\gamma_i=0}\\
    =&\Phi_i(x,y;X_i+\Delta X_i,Y_i+\Delta Y_i,\ellxi+\Delta\ellxi,\ellyi+\Delta\ellyi,\Delta \gamma_i)+O(\delta V^2) .
    \end{aligned}
    \label{eq:shifted_helper_function}
\end{equation}
The second equality follows from the multi-variable Taylor expansion of $\Phi_i$ about $(X_i,Y_i,\ellxi,\ellyi,0)$. Since $\Delta X_i,\Delta Y_i,\Delta\ellxi,\Delta\ellyi,\Delta\gamma_i$ are linear in $\delta V$, as established above, the discarded remainder is quadratic in these shifts and therefore $O(\delta V^2)$, consistent with limiting our analysis to first order in $\delta V$ throughout.

We see here that the truncation of the sum in Eq.~\eqref{eq:phi_expand_sum} constrains the analysis to disorder-induced variations in only these five parameters, encoding dot positions, widths and shear.

Recall $J_{\rm orb}=\bra{\Psi_-}H_0\ket{\Psi_-}-\bra{\Psi_+}H_0\ket{\Psi_+}$ [Eq.~\eqref{eq:J_split_exact}], which depends on $\delta V$ only implicitly, through the perturbed orbitals $\phi_1,\phi_2$ entering $\Psi_\pm$. From Eq.~\eqref{eq:shifted_helper_function}, $\phi_i$ is, to $O(\delta V^2)$, the clean orbital $\Phi_i$ evaluated at the shifted parameters $(X_i+\Delta X_i,Y_i+\Delta Y_i,\ellxi+\Delta\ellxi,\ellyi+\Delta\ellyi,\Delta\gamma_i)$. Consequently, $J_{\rm orb}$ depends on $\delta V$ only through the ten shifts $(\Delta X_i,\Delta Y_i,\Delta\ellxi,\Delta\ellyi,\Delta\gamma_i)_{i=1,2}$, and expanding to linear order about the unperturbed dot configuration gives
\begin{equation}
    \delta J_{\rm orb}:=J_{\rm orb}-J_0=\sum_{i=1,2}\left(\frac{\partial J_0}{\partial X_i}\Delta X_i+\frac{\partial J_0}{\partial Y_i}\Delta Y_i+\frac{\partial J_0}{\partial \ellxi}\Delta\ellxi+\frac{\partial J_0}{\partial \ellyi}\Delta\ellyi+\frac{\partial J_0}{\partial \gamma_i}\Delta\gamma_i\right)+O(\delta V^2),
    \label{eq:dJorb_params}
\end{equation}
with all derivatives evaluated at the clean dot configuration $\gamma_1=\gamma_2=0$.

Since each $\Delta\alpha_i$ ($\alpha\in\{X,Y,\ell_x,\ell_y,\gamma\}$) is a linear functional of $\delta V$ [Eq.~\eqref{eq:c_coeff}], each term of Eq.~\eqref{eq:dJorb_params} can be written directly as a convolution of $\delta V$ with a kernel that already includes the corresponding sensitivity $\partial J_0/\partial\alpha_i$. As an example, for $\alpha=X$ the derivative identity $\varphi_i^{(1,0)}=\sqrt2(x-X_i)/\ellxi   \varphi_i^{(0,0)}$ together with $\hbar\omega_{xi}=\hbar^2/(m\ellxi^2)$ turns the $X_i$-term of Eq.~\eqref{eq:dJorb_params} into
\begin{equation}
    \frac{\partial J_0}{\partial X_i}\Delta X_i=\frac{\partial J_0}{\partial X_i}\sqrt2\ellxi c_{1,0}^{(i)}=-\int d^2r   \frac{2m\ellxi^2}{\hbar^2}\frac{\partial J_0}{\partial X_i}(x-X_i)   \rho_i(\rv)   \delta V(\rv+\Rv)\equiv \int d^2 r   W_{Xi}(\rv)  \delta V(\rv+\Rv),
    \label{eq:WXi_example}
\end{equation}
with $W_{Xi}(\rv):=-\dfrac{2m\ellxi^2}{\hbar^2}\dfrac{\partial J_0}{\partial X_i}(x-X_i)   \rho_i(\rv)$. The remaining kernels follow by the same substitution, using the corresponding derivative identity and energy denominator in Eq.~\eqref{eq:c_coeff}:
\begin{subequations}
\begin{align}
    W_{Xi}(\rv) &= -\frac{2m\ellxi^2}{\hbar^2}\frac{\partial J_0}{\partial X_i}(x-X_i)   \rho_i(\rv), & W_{Yi}(\rv) &= -\frac{2m\ellyi^2}{\hbar^2}\frac{\partial J_0}{\partial Y_i}(y-Y_i)   \rho_i(\rv), \label{eq:general_geometric_kernelsa}\\
    W_{\ell xi}(\rv) &= -\frac{m\ellxi^3}{2\hbar^2}\frac{\partial J_0}{\partial \ellxi}\left[\frac{2(x-X_i)^2}{\ellxi^2}-1\right]\rho_i(\rv), & W_{\ell yi}(\rv) &= -\frac{m\ellyi^3}{2\hbar^2}\frac{\partial J_0}{\partial \ellyi}\left[\frac{2(y-Y_i)^2}{\ellyi^2}-1\right]\rho_i(\rv), \label{eq:general_geometric_kernelsb}\\
    W_{\gamma i}(\rv) &= -\frac{2\sqrt2   m   \ellxi\ellyi}{\hbar^2(\ellxi^2+\ellyi^2)}\frac{\partial J_0}{\partial \gamma_i}(x-X_i)(y-Y_i)   \rho_i(\rv), &&\label{eq:general_geometric_kernelsc}
\end{align}
\end{subequations}
for $i=1,2$, giving all ten kernels, each a simple polynomial in $\rv$ times the Gaussian weight $\rho_i(\rv)$, weighted by the sensitivity of $J_0$ to that parameter. Summing over the individual terms of Eq.~\eqref{eq:dJorb_params} gives the deformed-orbital contribution to the noisy exchange
\begin{equation}
    \delta J_{\rm orb}=\int d^2r   W_{\rm orb}(\rv)   \delta V(\rv+\Rv), \qquad W_{\rm orb}(\rv)=\sum_{i=1,2}\sum_{\alpha} W_{\alpha i}(\rv),
    \label{eq:Worb_def}
\end{equation}
with the sum running over the ten parameters $\alpha_i\in\{X_i,Y_i,\ellxi,\ellyi,\gamma_i\}_{i=1,2}$.

Combining Eqs.~\eqref{eq:WB_def} and \eqref{eq:Worb_def}, the exchange energy is, to linear order in the disorder field,
\begin{equation}
    J\approx J_0+\int d^2r   \big[W_B(\rv)+W_{\rm orb}(\rv)\big]   \delta V(\rv+\Rv)\equiv J_0+\int d^2r   W(\rv)   \delta V(\rv+\Rv),
    \label{eq:J_total_kernel}
\end{equation}
identifying the total linear-response kernel $W=W_B+W_{\rm orb}$.

We now show how the geometric kernels simplify in the symmetric setup, assuming that the clean double-well potential is mirror symmetric about both axes, $V_{\rm conf}(x,y)=V_{\rm conf}(-x,y)=V_{\rm conf}(x,-y)$, i.e., two identical dots placed symmetrically about the origin, where
\begin{align}
    (X_1,X_2,Y_1,Y_2,\ell_{x1},\ell_{x2},\ell_{y1},\ell_{y2},\gamma_1,\gamma_2)=(0,0,d/2,-d/2,\ell_x,\ell_x,\ell_y,\ell_y,0,0)=:\boldsymbol \Theta_0.
\end{align}
Because $V_{\rm conf}$ is mirror symmetric about both axes, $J_0$ takes the same value for any two dot configurations that are mirror images of each other, which fixes its derivatives at $\boldsymbol\Theta_0$. Under $x\to-x$ each dot is mapped onto itself, while a displacement $X_i$ or a shear $\gamma_i$ changes sign [Eq.~\eqref{eq:helper_def}]. A displacement or shear by $+\delta$ is thus the mirror image of one by $-\delta$ and yields the same $J_0$, so that
\begin{equation}
    \frac{\partial J_0}{\partial X_i}\bigg|_{\boldsymbol\Theta_0}=\frac{\partial J_0}{\partial \gamma_i}\bigg|_{\boldsymbol\Theta_0}=0.
    \label{eq:sym_mirror_x}
\end{equation}
Furthermore, because the two dots are identical and placed symmetrically about $y=0$, displacing dot 1 by $\delta Y$ is equivalent to displacing dot 2 by $-\delta Y$ for the exchange interaction. Analogously, changing the width of either dot 1 or dot 2 by the same length leads to the same response in the exchange, so that
\begin{equation}
    \frac{\partial J_0}{\partial Y_1}\bigg|_{\boldsymbol\Theta_0}=-\frac{\partial J_0}{\partial Y_2}\bigg|_{\boldsymbol\Theta_0},\qquad \frac{\partial J_0}{\partial \ell_{y1}}\bigg|_{\boldsymbol\Theta_0}=\frac{\partial J_0}{\partial \ell_{y2}}\bigg|_{\boldsymbol\Theta_0},\qquad \frac{\partial J_0}{\partial \ell_{x1}}\bigg|_{\boldsymbol\Theta_0}=\frac{\partial J_0}{\partial \ell_{x2}}\bigg|_{\boldsymbol\Theta_0}.
    \label{eq:sym_mirror_y}
\end{equation}
Varying the interdot distance $d$ at fixed midpoint, $Y_{1,2}=\pm d/2$, moves the two dots in opposite directions, while varying the common width $\ell_\alpha$, $\ell_{\alpha1}=\ell_{\alpha2}=\ell_\alpha$ with $\alpha\in\{x,y\}$, widens or narrows both dots by the same amount. By the chain rule and Eq.~\eqref{eq:sym_mirror_y},
\begin{equation}
    \frac{\partial J_0}{\partial d}=\frac12\left(\frac{\partial J_0}{\partial Y_1}-\frac{\partial J_0}{\partial Y_2}\right)=\frac{\partial J_0}{\partial Y_1},\qquad \frac{\partial J_0}{\partial \ell_\alpha}=\frac{\partial J_0}{\partial\ell_{\alpha1}}+\frac{\partial J_0}{\partial\ell_{\alpha2}}=2\frac{\partial J_0}{\partial\ell_{\alpha1}},
    \label{eq:collective_derivatives}
\end{equation}
all evaluated at $\boldsymbol\Theta_0$. Note that the common-width derivative $\partial_{\ell\alpha}J_0$ is twice the per-dot derivative, since both dots contribute equally. With Eq.~\eqref{eq:sym_mirror_x} the kernels $W_{Xi}$ and $W_{\gamma i}$ vanish, and using Eqs.~\eqref{eq:sym_mirror_y} and \eqref{eq:collective_derivatives} the remaining kernels $W_{Yi}$, $W_{\ell xi}$ and $W_{\ell yi}$ of Eqs.~\eqref{eq:general_geometric_kernelsa} and \eqref{eq:general_geometric_kernelsb} combine pairwise into the kernels $W_d=W_{Y1}+W_{Y2}$, $W_{\ell y}=W_{\ell y1}+W_{\ell y2}$ and $W_{\ell x}=W_{\ell x1}+W_{\ell x2}$ of the main text, Eqs.~\eqref{eq:Wd_main}--\eqref{eq:Wlx_main}.

We also verified Eqs.~\eqref{eq:sym_mirror_x} and \eqref{eq:sym_mirror_y} numerically by finite differences of $J_0$ about $\boldsymbol\Theta_0$ for the geometry considered in this work (Fig.~\ref{fig:2Kernels}).

\section{Fourier Conventions and Noise Spectra}
\label{app:fourier}
We use the Fourier conventions
\begin{subequations}
\begin{align}
    c^{\rm t}(\tau)&=\int_{-\infty}^{\infty}\frac{d\omega}{2\pi}e^{-i\omega\tau}s^{\rm t}(\omega), & s^{\rm t}(\omega)&=\int_{-\infty}^{\infty}d\tau\,e^{i\omega\tau}c^{\rm t}(\tau),\\
    C_V(r)&=\int\frac{d^2k}{(2\pi)^2}e^{i\kv\cdot\rv}S_V(\kv), & S_V(\kv)&=\int d^2r\,e^{-i\kv\cdot\rv}C_V(r),
\end{align}
\end{subequations}
and $\tilde W(\kv)=\int d^2r\,e^{-i\kv\cdot\rv}W(\rv)$ for the kernels, i.e., all factors of $2\pi$ are carried by the integrals over frequency and wavevector. For the $1/f$ noise of the main text we use
\begin{subequations}
\begin{align}
    s^{\rm t}(\omega)&=\frac{\pi}{\ln(\omega_{\rm uv}/\omega_{\rm ir})}\frac{\theta(|\omega|-\omega_{\rm ir})\theta(\omega_{\rm uv}-|\omega|)}{|\omega|},\label{eq:1overf_spectrum}\\
    c^{\rm t}(\tau)&=\frac{1}{\ln(\omega_{\rm uv}/\omega_{\rm ir})}\int_{\omega_{\rm ir}}^{\omega_{\rm uv}}d\omega\frac{\cos(\omega\tau)}{\omega},\label{eq:1overf_two_point_correlator}
\end{align}
\end{subequations}
where the prefactor ensures $c^{\rm t}(0)=1$.

\section{Disorder with Gaussian Autocorrelation Function}
\label{app:gaussian}
\begin{figure*}
    \centering
    \includegraphics[width=1\linewidth]{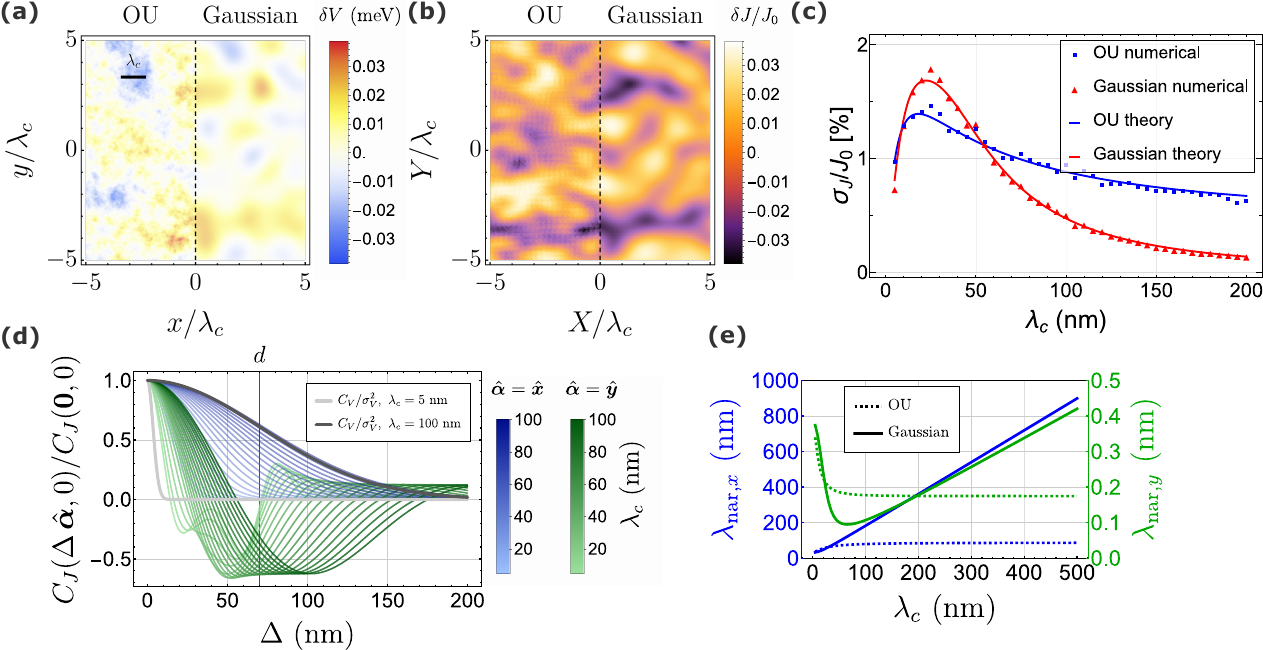}
    \caption{Comparison of disorder with OU and Gaussian autocorrelation functions, with $\sigma_V=0.01$~meV throughout. (a) Disorder realization $\delta V(\rv)$ with $\lambda_c=30$~nm, generated from the same white noise and filtered with $\sqrt{S_{V,{\rm OU}}}$ for $x<0$ and with $\sqrt{S_{V,{\rm G}}}$ for $x>0$ (separated by the dashed line), and (b) the resulting relative change of the exchange, $\delta J(\Rv)/J_0$, computed numerically within the HL approximation as a function of the center-of-mass position $\Rv=(X,Y)$. The bar in (a) indicates $\lambda_c$. (c) Relative exchange fluctuations $\sigma_J/J_0$ of the stationary double dot versus $\lambda_c$ for OU-correlated (blue) and Gaussian-correlated (red) disorder, from the kernel theory (lines) and from numerical HL simulations of 500 disorder realizations per $\lambda_c$ (markers). (d) Normalized exchange correlator $C_J(\Delta\,\ahat,0)/C_J(\boldsymbol 0,0)$ for Gaussian autocorrelations, analogous to Fig.~\ref{fig:3Exchange_Correlations}(c), for $\lambda_c$ between 5 and 100~nm (light to dark). Gray lines show $C_{V,{\rm G}}(\Delta)/\sigma_V^2$ for $\lambda_c=5$~nm and $100$~nm, and the vertical line marks $\Delta=d$. (e) Narrowing lengths $\lambda_{{\rm nar},x}=\lambda_{\rm nar}(0)$ (blue, left axis) and $\lambda_{{\rm nar},y}=\lambda_{\rm nar}(\pi/2)$ (green, right axis) [Eq.~\eqref{eq:narrowing_length}] versus $\lambda_c$ for OU-correlated (dashed) and Gaussian-correlated (solid) disorder.}
    \label{fig:App_Gaussian}
\end{figure*}
Here we compare the OU disorder of the main text, $C_{V,{\rm OU}}(r)=\sigma_V^2e^{-r/\lambda_c}$ with spectrum $S_{V,{\rm OU}}(k)=2\pi\sigma_V^2\lambda_c^2/\left(1+\lambda_c^2k^2\right)^{3/2}$, with Gaussian autocorrelation functions, $C_{V,{\rm G}}(r)=\sigma_V^2e^{-r^2/\lambda_c^2}$ with spectrum $S_{V,{\rm G}}(k)=\pi\sigma_V^2\lambda_c^2e^{-\lambda_c^2k^2/4}$. Both share the same variance and the definition $C_V(\lambda_c)/C_V(0)=1/e$ of the correlation length, but differ at short distances. The OU spectrum decays only as a power law, $S_{V,{\rm OU}}\propto k^{-3}$ for $\lambda_ck\gg1$, whereas the Gaussian spectrum is cut off exponentially for $k\gtrsim2/\lambda_c$. Fig.~\ref{fig:App_Gaussian}(a) illustrates this difference with a single realization for $\lambda_c=30$~nm, in which the same white noise is filtered with the OU spectrum for $x<0$ and with the Gaussian spectrum for $x>0$. The disorder with Gaussian autocorrelation is visibly smoother and lacks the short-range fluctuations of the OU disorder. Fig.~\ref{fig:App_Gaussian}(b) shows the corresponding exchange map, computed with the numerical procedure of Sec.~\ref{sec:disorder_fields}.

Fig.~\ref{fig:App_Gaussian}(c) shows the exchange fluctuations $\sigma_J/J_0$ of the stationary double dot as a function of $\lambda_c$. The lines show the kernel theory, $\sigma_J^2=C_J(\boldsymbol 0,0)$ [Eq.~\eqref{eq:C_J}], and the markers the numerical HL results, each obtained from 500 disorder realizations evaluated at $\Rv=\boldsymbol 0$. Theory and simulations agree well for both disorder types, which verifies the kernel theory. The good agreement is expected, since the numerical simulation also assumes parabolic confinement for the single-particle wavefunctions, fitted near the expected minima. This approximation corresponds to the assumption in the derived kernel theory where we truncated the perturbation theory to account for matrix elements with excited states $n_x+n_y\leq 2$. For both OU- and Gaussian-correlated disorder, $\sigma_J$ is largest at an intermediate correlation length and decreases towards both limits. For $\lambda_c\to\infty$, the disorder approaches a uniform shift of the potential, to which the exchange is insensitive (Sec.~\ref{sec:kernels}), and for $\lambda_c\to0$, the fluctuations average out over the Gaussian orbitals. At large $\lambda_c$, $\sigma_J$ decreases faster for the Gaussian case, since its spectrum retains little weight at the wavevectors to which the kernel is sensitive, whereas the power-law tail of the OU spectrum still contributes there.

Fig.~\ref{fig:App_Gaussian}(d) shows the normalized exchange correlator in the case of Gaussian autocorrelations, analogous to Fig.~\ref{fig:3Exchange_Correlations}(c) for OU disorder. Here, the correlator depends more strongly on $\lambda_c$. Along $x$ it broadens with $\lambda_c$ and approaches the disorder correlator itself for the largest $\lambda_c$ shown, and along $y$ the anticorrelation minimum moves to larger lags. For OU disorder, in contrast, the curves converge at large $\lambda_c$. There, $S_{V,{\rm OU}}\approx2\pi\sigma_V^2/(\lambda_ck^3)$ at the wavevectors relevant for the kernel, so $\lambda_c$ only enters as a prefactor that cancels in the normalized correlator, whose shape is then set by the kernel alone. In both cases the anticorrelation along $y$ persists, since it originates from the kernel.

Fig.~\ref{fig:App_Gaussian}(e) shows the resulting narrowing lengths for transversal and longitudinal shuttling, $\lambda_{{\rm nar},x}=\lambda_{\rm nar}(0)$ and $\lambda_{{\rm nar},y}=\lambda_{\rm nar}(\pi/2)$ [Eq.~\eqref{eq:narrowing_length}], as a function of $\lambda_c$. For OU-correlated disorder, both saturate at large $\lambda_c$, consistent with the converging correlators, so that the narrowing length is primarily set by the double-dot geometry. For disorder with a Gaussian autocorrelation function, in contrast, the narrowing lengths do not saturate but grow as $\lambda_{\rm nar}\propto\lambda_c$ at large $\lambda_c$.

The narrowing length [Eq.~\eqref{eq:narrowing_length}] compares the exchange fluctuations that survive averaging along the path with the full exchange variance $\sigma_J^2$ of the stationary double dot, by which it is normalized. It is therefore small when most of $\sigma_J^2$ comes from fluctuations that are easy to average out. Since its spectrum decays only as a power law, OU-correlated disorder stays rough on the scale of the double dot even for large $\lambda_c$, and retains weight at the wavevectors to which the double dot is most susceptible [Fig.~\ref{fig:2Kernels}(f)]. These short-range fluctuations dominate $\sigma_J^2$, which stays comparatively large [Fig.~\ref{fig:App_Gaussian}(c)]. They are correlated only over short distances, so they average out efficiently and $\lambda_{\rm nar}$ saturates at a value set by the double-dot geometry. Gaussian-correlated disorder lacks these short-range fluctuations, since its spectrum is cut off exponentially for $k\gtrsim 2/\lambda_c$. For $\lambda_c\gg d$, the double dot then sees only the weak variation of a smooth landscape. This makes $\sigma_J^2$ small, but since the landscape changes only on the scale $\lambda_c$, the remaining exchange fluctuations stay correlated over this distance and are hard to average out, so that $\lambda_{\rm nar}\propto\lambda_c$. The larger narrowing length thus reflects a weaker improvement relative to the stationary gate, while in absolute terms Gaussian-correlated disorder still causes much smaller exchange fluctuations.
\section{Gate Layouts for Parallel Shuttling Lanes with Tunable Exchange}
\label{app:individual_control}
\begin{figure}
    \centering
    \includegraphics[width=0.7\linewidth]{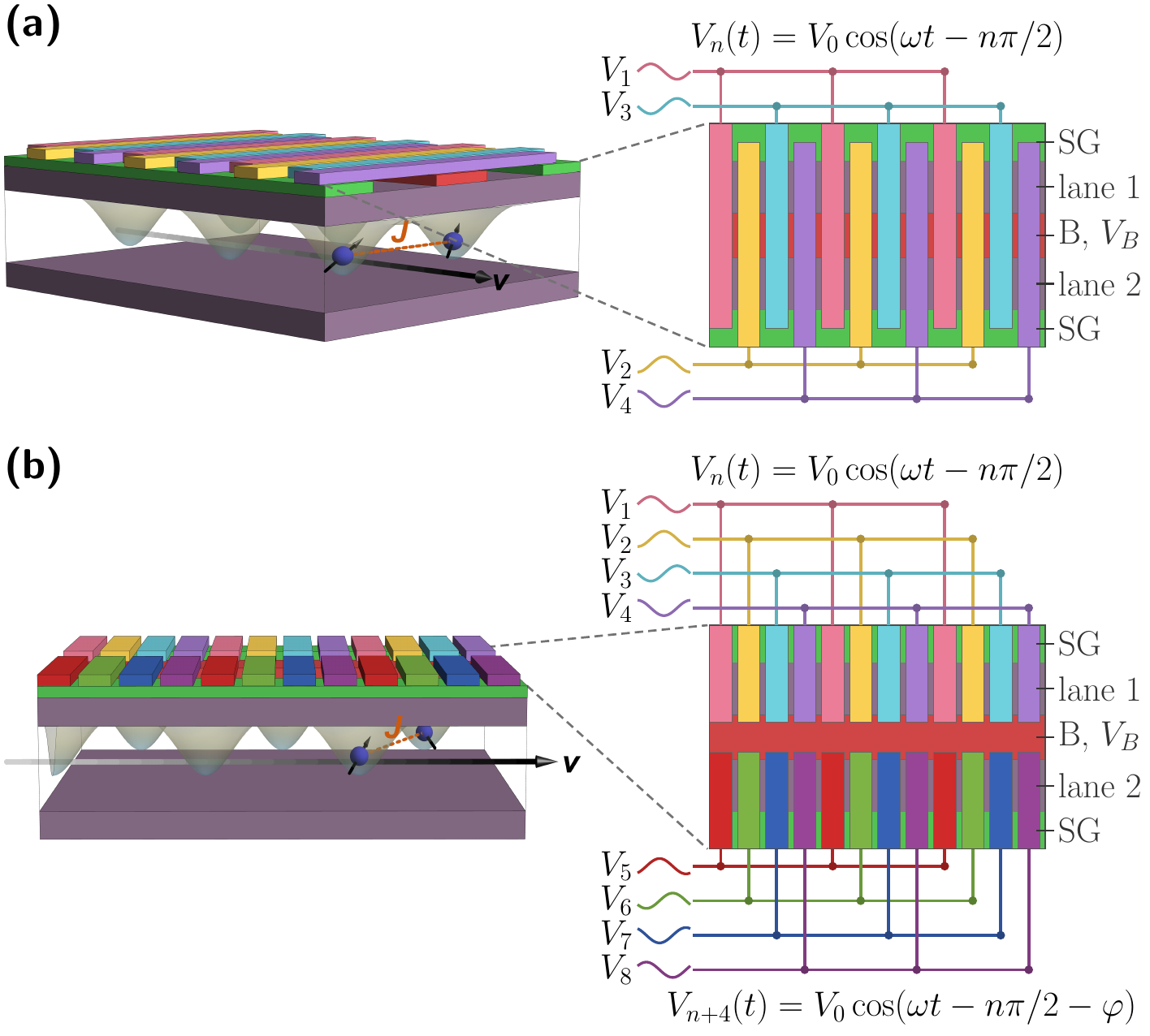}
    \caption{Possible gate layouts for the exchange-conveyor shuttle, in perspective (left) and top view (right). (a) Shared lanes. A wide channel between the screening gates (SG, green) hosts two parallel shuttling lanes, separated by a barrier gate (B, red) whose voltage $V_B$ sets the exchange $J$. The clavier gates span both lanes and are wired to four signals $V_n(t)=V_0\cos(\omega t-n\pi/2)$, so that both dots move together at velocity $v$, perpendicular to the interdot axis. (b) Individually controlled lanes. The clavier gates are split at the barrier gate, so that the upper lane is driven by $V_1,\dots,V_4$ and the lower lane by $V_5,\dots,V_8$, eight signals in total. A phase offset $\varphi$ between the two sets makes one dot lag behind the other, mimicking diagonal shuttling.}
    \label{fig:App_Diagonal_Shuttling}
\end{figure}

Experimentally, conveyor-mode shuttling is implemented with a series of top gates driven by at least three phase-shifted oscillating signals, which create a sinusoidal potential that propagates along a channel and carries the dots with it~\cite{Taylor2005,Seidler2022,Struck2024,xueSiSiGeQuBus2024,DeSmet2025,ademiDistributingEntanglementSemiconductor2026}. Top gates that share the same input signal are called clavier gates.

Fig.~\ref{fig:App_Diagonal_Shuttling}(a) shows a possible layout for transversal shuttling. Compared with a single-lane conveyor, the gap between the screening gates is widened to host two parallel lanes, and a barrier gate runs between them, which separates the lanes and sets the exchange between the two dots. In this layout, every clavier gate spans both lanes, so the two dots of the double dot always move together.

Splitting the clavier gates at the barrier gate [Fig.~\ref{fig:App_Diagonal_Shuttling}(b)] gives each lane its own conveyor, driven by its own set of signals. The dots within one lane still move together, but the two lanes can now be operated independently. For instance, one lane can hold its dot while the other moves, or the two lanes can move at different velocities. This comes at the cost of additional control lines, which makes fan-out harder~\cite{vandersypenInterfacingSpinQubits2017}.

This additional freedom has two uses. First, the potential offset between the two lanes can be adjusted during shuttling. A static detuning along the path can then be compensated, which keeps the double dot in the symmetric setup throughout the protocol. This requires the local detuning to be mapped beforehand as a function of position along both lanes, which makes the calibration more demanding.

Second, a constant phase offset between the two conveyors makes one dot lag behind the other, so that the double dot moves at a finite angle $\theta$ to the transversal direction. Its velocity then has a component along the interdot axis, which shortens the narrowing length $\lambda_{\rm nar}(\theta)$. For our geometry, the improvement is sizable mainly for $\theta\gtrsim45^\circ$ [inset of Fig.~\ref{fig:4Motional_Narrowing_In_Exchange}(a)]. At such angles, however, a dot hosting a qubit comes close to the neighboring empty dots of the other lane and develops a finite tunnel coupling to them. An eight-phase conveyor driven with two tones, which lifts every second dot~\cite{DeSmet2025}, avoids this and makes angles around and above $45^\circ$ accessible. As $\theta\to90^\circ$, however, the interdot distance $d/\cos\theta$ becomes too large to maintain a finite exchange in this architecture.

\section{Variability of the Exchange Two-Point Correlator due to Static Charge Disorder}
\label{app:static_disorder_kernel}
\begin{figure}[b]
    \centering
    \includegraphics[width=0.7\linewidth]{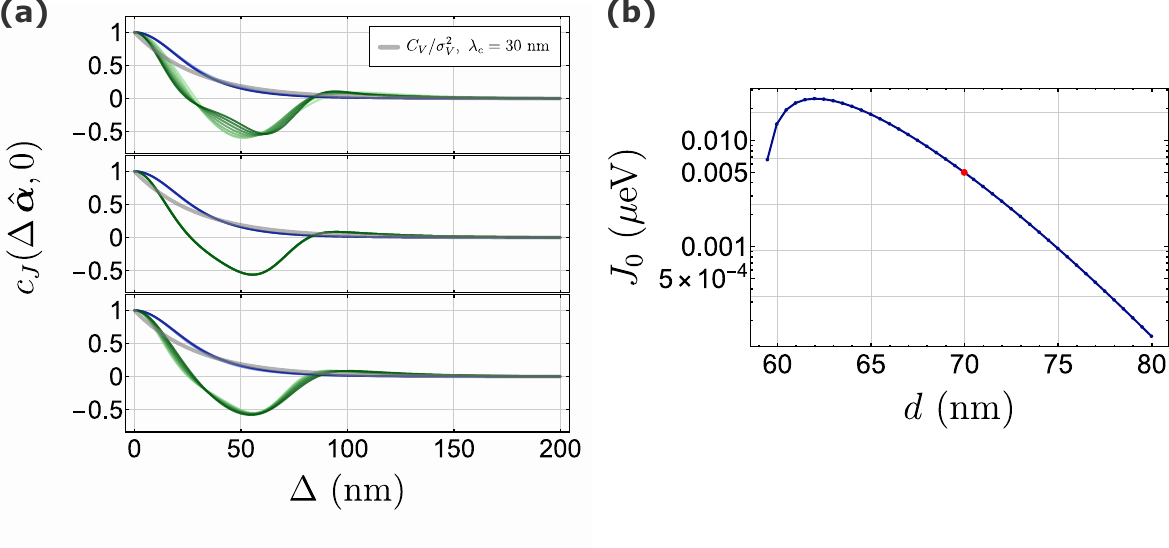}
    \caption{(a) Normalized exchange correlator $c_{J,\alpha}(\Delta)=C_J(\Delta\,\ahat,0)/C_J(\boldsymbol 0,0)$ along $\ahat=\xhat$ (blue) and $\ahat=\yhat$ (green) for OU disorder with $\lambda_c=30$~nm and $\sigma_V=0.01$~meV, when varying one confinement parameter at a time while keeping the others at their nominal values: $d_V$ from $63.98$ to $75.98$~nm, i.e., $d$ from $63.98$ to $75.98$~nm (top), $\ell_{V,x}$ from $19.2$ to $21.2$~nm, i.e., $\ell_x$ from $12.80$ to $13.46$~nm (middle), and $\ell_{V,y}$ from $19.2$ to $21.2$~nm, i.e., $\ell_y$ from $12.81$ to $13.46$~nm (bottom), with seven equally spaced values each (light to dark). The gray line shows the normalized disorder correlator $C_V(\Delta)/\sigma_V^2$. (b) Clean HL exchange $J_0$ versus the fitted interdot distance $d$, obtained by varying $d_V$ at fixed $\mu$, $\ell_{V,x}$ and $\ell_{V,y}$. The red point marks the nominal configuration used throughout this work.}
    \label{fig:App_Correlator_Variability}
\end{figure}
In Sec.~\ref{sec:static_disorder} we assumed that the static charge disorder deforms the double-dot confinement too little to change the normalized exchange correlator $c_{J,\alpha}$. Here we check this assumption. Ref.~\cite{samadiStatisticalStructureCharge2026b} reports the statistics of the double-dot parameters in Si/SiGe devices with charged interface defects. For the lower defect density $\rho_1=5\times10^9~{\rm cm}^{-2}$, the interdot distance varies with a standard deviation of $3.1$~nm and the confinement length along the interdot axis with a standard deviation of $0.235$~nm (Table~I of Ref.~\cite{samadiStatisticalStructureCharge2026b}). We therefore vary the parameters of our confinement [Eq.~\eqref{eq:Vconf_gauss}] by roughly two standard deviations, $d_V$ by $\pm6$~nm and $\ell_{V,x}$ and $\ell_{V,y}$ by $\pm1$~nm, one at a time, and recompute the kernel and the normalized exchange correlator for each configuration.

Fig.~\ref{fig:App_Correlator_Variability}(a) shows that these variations do not change the normalized correlator sizeably. Varying the confinement widths leaves it essentially unchanged, and varying the interdot distance only slightly shifts the anticorrelation along $y$, while the correlator along $x$ remains unaffected. This justifies using the same normalized correlator $c_{J,\alpha}$ for all devices and positions in Eqs.~\eqref{eq:C_eta} and \eqref{eq:C_gamma}.

Larger variations of the interdot distance, however, would bring the double dot out of the physical regime of the HL approximation. Fig.~\ref{fig:App_Correlator_Variability}(b) shows the clean exchange $J_0$ as a function of the fitted interdot distance $d$. As $d$ decreases from its nominal value of $70$~nm, $J_0$ first increases, but below about $62$~nm it drops abruptly and changes sign at $d\approx59$~nm, the unphysical behavior of the HL approximation for Gaussian-like confinement discussed in Sec.~\ref{sec:kernels}~\cite{pedersenInfluenceConfiningPotentials2010}. The variations considered in panel (a) stay well within the physical regime.

\twocolumngrid

\bibliography{library}% Produces the bibliography via BibTeX.

\end{document}